\pdfoutput=1
\documentclass[a4paper,fleqn]{cas-sc}
\usepackage[numbers,sort&compress]{natbib}
\usepackage{amsmath,amssymb,booktabs}
\usepackage[capitalise]{cleveref}
\usepackage{siunitx}
\graphicspath{{figures/}}

\newcommand{\Ein}{E_{\mathrm{in}}}
\newcommand{\pin}{\mathbf{p}_{n,\mathrm{in}}}
\newcommand{\pout}{\mathbf{p}_{n,\mathrm{out}}}
\newcommand{\cmf}{\mathrm{cm}}
\newcommand{\Emaxshape}{E_{\max}^{\mathrm{shape}}}
\newcommand{\Emaxevent}{E_{\max}^{\mathrm{event}}}
\definecolor{fitcolor}{RGB}{200,70,0}
\newcommand{\fit}[1]{\textcolor{fitcolor}{#1}}

\shorttitle{Direct nuclear recoil and light-ion production in OpenMC}
\shortauthors{P. K. Romano and E. E. Peterson}
\ExplSyntaxOn
\cs_set:Npn \__first_footerline:
  {
    \group_begin:
    \small \sffamily \__short_authors: :~ { \rmfamily \itshape Preprint }
    \group_end:
  }
\ExplSyntaxOff

\begin{document}
\let\WriteBookmarks\relax
\title[mode=title]{Direct nuclear recoil and light-ion production in OpenMC}

\author[anl]{Paul K. Romano}[orcid=0000-0002-1147-045X]
\cormark[1]
\ead{promano@anl.gov}

\author[mit]{Ethan E. Peterson}[orcid=0000-0002-5694-7194]
\ead{peterson@psfc.mit.edu}

\affiliation[anl]{organization={Argonne National Laboratory},
                  addressline={9700 S. Cass Ave.},
                  city={Lemont},
                  postcode={60439},
                  state={IL},
                  country={United States}}

\affiliation[mit]{organization={Plasma Science and Fusion Center, MIT},
                  addressline={77 Massachusetts Ave.},
                  city={Cambridge},
                  postcode={02139},
                  state={MA},
                  country={United States}}

\cortext[1]{Corresponding author}

\begin{abstract}
Radiation damage calculations require the energy spectra of primary knock-on
atoms (PKAs), the nuclei recoiling from neutron reactions. These spectra are
usually computed from a multigroup neutron flux and precomputed recoil matrices.
We developed a capability for the OpenMC Monte Carlo code that produces recoil
nuclei and light ions directly during neutron transport. The recoil is
reconstructed at each collision from the sampled emitted particles by energy and
momentum conservation. A nine-coefficient surrogate model based on evaporation
and pre-equilibrium physics supplies light-ion distributions missing from the
processed data. With OpenMC's tallies, users can compute detailed PKA spectra by
reaction, nuclide, and energy. Across 56,431 comparisons with ENDF/B-VIII.1
data, mean recoil energies for elastic and inelastic neutron scattering agree
within a few percent or better. Agreement is more limited for charged-particle
reactions that rely on the surrogate, with mean recoil energies differing by
several to more than ten percent, and for reactions emitting several particles,
which are sampled without correlations. For steel in a fusion vacuum-vessel
spectrum, total PKA yields from OpenMC agree with the SPECTRA-PKA code within
0.24\%. For tungsten, SPECTRA-PKA overpredicts elastic and capture rates by 33\%
and 64\% because its recoil matrices lack resonance self-shielding, which
continuous-energy transport accounts for.
\end{abstract}


\maketitle

\section{Introduction}
\label{sec:introduction}


In fission and fusion energy systems, neutron irradiation degrades materials
over time: energetic collisions between neutrons and atomic nuclei produce
atomic defects that then evolve over longer timescales. Understanding and
predicting the effects of radiation damage is thus important for quantifying
the operational lifetime of components within these systems~\cite{zinkle2013}.
The effects of neutron irradiation in fission systems are comparatively well
understood thanks to decades of nuclear reactor operation. The effects in fusion
systems are less well understood because no facility has yet produced fusion
neutrons at the intensity expected in a power plant~\cite{knaster2016}. Without
experiments that reproduce the environment of a fusion power plant, scientists
and engineers must rely on modeling and simulation to study radiation damage to
materials in a hypothetical design~\cite{wirth2011}.


There are two common approaches for evaluating radiation damage in materials:
(1) calculating a scalar damage metric, such as displacements per atom (dpa),
that quantifies the amount of damage expected in a material, and (2) multiscale
materials modeling, which combines atomistic, mesoscale, and continuum models to
study the effects of radiation damage~\cite{wirth2011}. Both approaches start
from the production of recoiling nuclei, whose spatial and energy distribution
is determined by neutron transport. These recoils are referred to as
\emph{primary knock-on atoms} (PKAs) because each one initiates a cascade of
atomic displacements that can ultimately leave stable atomic
defects~\cite{nordlund2018primary}. Accurately predicting the distribution of
nuclear recoils is therefore the first step in both approaches.


In the first approach, where the goal is to evaluate dpa, a nuclear data
processing code such as NJOY integrates the recoil energy distribution of each
nuclear reaction with an energy-partition function, which estimates the fraction
of recoil energy available for atomic displacements, to form a
\emph{damage-energy} cross section~\cite{macfarlane2010}. Integrating the
product of the damage-energy cross section and the neutron flux from a transport
simulation gives the rate at which energy available for atomic displacements is
deposited in the material. A model such as that of Norgett, Robinson, and
Torrens (NRT)~\cite{norgett1975} then converts the damage-energy rate to dpa
using a displacement threshold energy and an efficiency factor. In this
approach, the transport simulation never computes the recoil distribution
explicitly; the distribution is embedded in the precomputed damage-energy cross
section.


The NRT model is the most widely used approach for computing dpa and forms the
basis of standards such as ASTM E693~\cite{astm_e693} and ASTM
E521~\cite{astm_e521}. NRT-dpa is useful for roughly quantifying the amount of
damage expected in a material, and comparing NRT-dpa between two designs can
indicate which is expected to be more resilient to radiation damage. However,
the NRT model is known to overestimate the number of stable defects because it
does not account for defects that recombine within the initial collision
cascade~\cite{nordlund2018primary}. This limitation led to improved models such
as athermal-recombination-corrected dpa (arc-dpa)~\cite{nordlund2018}, which
accounts for recombination through an efficiency that depends on the damage
energy of each recoil. Standard NJOY processing, however, provides only the
damage-energy cross section, which is already integrated over recoil energy, so
it cannot be reweighted to compute arc-dpa or other responses that depend on
individual recoil energies.


In the second, more rigorous, approach, multiscale materials modeling begins at
the atomic scale, where molecular dynamics (MD) simulations are typically used
to study the initial damage cascade produced by a recoiling nucleus. An MD
simulation can determine the number and arrangement of defects that survive a
single recoil event~\cite{nordlund2018primary}. A neutron transport simulation
is therefore needed to provide the distribution of recoils produced in the
material, which can then be sampled to set the initial conditions for a set of
MD simulations. Because many neutron transport codes cannot provide recoil
distributions directly, dedicated codes have been developed to compute recoil
spectra from a neutron flux spectrum for a material of interest. A historical
example is SPECTER~\cite{greenwood1985}. A more modern example is SPECTRA-PKA,
which computes detailed PKA spectra by multiplying a multigroup neutron spectrum
by recoil matrices processed with the GROUPR module of
NJOY~\cite{gilbert2015,gilbert2018}.


Although both approaches can, in principle, be carried out without computing the
recoil distribution in the transport simulation, computing it directly offers
several advantages:
\begin{itemize}
\item For scalar damage metrics, access to the recoil distribution allows the
recoil energies to be weighted according to any damage model, such as NRT-dpa
or arc-dpa.
\item For multiscale materials modeling, obtaining the recoil distribution
directly from the transport simulation eliminates the need to run a separate
code.
\item Computing recoil distributions during transport accounts for resonance
self-shielding. Multiplying a multigroup flux spectrum by group cross sections
that lack self-shielding corrections can overpredict reaction rates; Gilbert et
al.\ showed that this effect is important for tungsten~\cite{gilbert2017}, one
of the primary materials of interest for radiation damage in fusion systems.
\item Recoil distributions have many known issues, both in the underlying
nuclear data evaluations and in their processing through codes such as
NJOY~\cite{chen2020,chen2022capture,chen2022data}. Reconstructing recoils from
the emitted-particle distributions during transport avoids several of these
issues.
\end{itemize}


The primary goal of this work is to enable the direct calculation of nuclear
recoil production in OpenMC~\cite{romano2015}, a community-developed Monte
Carlo (MC) particle transport code. Other MC codes, such as
PHITS~\cite{sato2024}, Geant4~\cite{agostinelli2003,allison2016}, and
FLUKA~\cite{ahdida2022,ballarini2024}, can already compute recoil
distributions; their recoil capabilities and applications are described in
Refs.~\cite{ogawa2014,iwamoto2017,furuta2026} for PHITS, Ref.~\cite{guo2016}
for Geant4, and Refs.~\cite{vlachoudis2023,hugo2024} for FLUKA. However, these
general-purpose codes are not primarily tailored to nuclear energy
applications. OpenMC has become widely used for the design
and analysis of fission and fusion
systems~\cite{romano2021depletion,valentine2022,peterson2024r2s}, so enabling
direct recoil production in OpenMC will allow its users to carry out more
detailed and consistent radiation damage calculations for these applications.
Because the recoiling nucleus is generated at each collision, the capability
retains its location, energy, direction, and the reaction that produced it, and
OpenMC's existing tallies can resolve PKA spectra by reaction, product species,
and energy.


Producing recoils directly requires sampling the distributions of all other
particles emitted in the nuclear reaction. OpenMC's HDF5 libraries, which are
typically generated from ACE files, contain neutron and photon emission
distributions but omit the energy-angle distributions of emitted charged
particles such as protons and alpha particles. For reactions whose
charged-particle energies are not fixed by two-body kinematics, we introduce a
compact light-ion surrogate fitted to evaluated charged-particle distributions.
The surrogate enables OpenMC to reconstruct recoil and light-ion distributions
for all supported reactions without adding charged-particle distributions to its
HDF5 libraries.


To assess the capability, we ask three questions: how well do OpenMC's recoil
distributions match those implied by the evaluated nuclear data, how well do
they match recoil spectra from the established NJOY and SPECTRA-PKA workflow,
and how much do recoil production and scoring add to the computational cost of a
transport calculation? Neither of the first two comparisons has an exact answer
as its reference, because the evaluated data, OpenMC's implementation, and the
NJOY and SPECTRA-PKA processing all have limitations. We first compare recoil
and light-ion distributions from OpenMC with references constructed from
evaluated emission data across reaction classes, target nuclides, and incident
energies in the ENDF/B-VIII.1 library~\cite{nobre2026}. These comparisons check
how OpenMC computes the recoil from conservation of momentum and energy
separately from the approximations used for missing charged-particle
information. For multiparticle reactions, we compare with the recoil
distributions stored in the evaluations, which we also test for consistency with
the emission data in the same evaluations. We then compare PKA spectra for two
representative fusion materials, 316L stainless steel and tungsten, with
SPECTRA-PKA using matched nuclear data, which tests the complete workflow.
Finally, we measure the computational cost of generating recoils and scoring
their spectra. Together, these assessments identify the limitations of the
capability and distinguish those arising from modeled emission, nuclear data
processing, and the evaluated data themselves.

\section{Methods}
\label{sec:methods}

To determine the energy and direction of the residual nucleus following a
nuclear reaction, OpenMC applies momentum conservation once every other particle
emitted in the reaction is known. The method combines a common kinematic
framework, in which momentum conservation and a shared energy budget constrain
each final state, with reaction-specific rules for constructing the products
that the processed HDF5 libraries do not fully specify. \Cref{sec:kinematics}
introduces the conservation relations and energy bookkeeping common to all
reactions, \cref{sec:reactions} describes the treatment of each reaction class,
\cref{sec:surrogate} presents the light-ion surrogate and its fitting, and
\cref{sec:scoring} explains how the generated products are scored to form PKA
spectra.

\subsection{Overview and kinematic framework}
\label{sec:kinematics}

For a neutron incident on a stationary target nucleus,\footnote{Thermal motion
of the target nucleus in elastic scattering is discussed in \cref{sec:elastic}.}
momentum
conservation gives the momentum of the residual nucleus in terms of the momenta
of the other emitted particles:
\begin{equation}
  \mathbf p_R = \pin - \sum_i \mathbf p_i ,
  \label{eq:momentum}
\end{equation}
where $\pin$ is the incident neutron momentum, $\mathbf p_i$ is the momentum of
emitted particle $i$, and $\mathbf p_R$ is the residual momentum. The residual
nucleus is the product that remains after all neutrons, photons, and light ions
(protons, deuterons, tritons, helions, and alpha particles) have been
emitted.\footnote{We follow nuclear-reaction usage in calling the product the
\emph{residual nucleus}, or simply the residual, when referring to its identity,
mass, excitation, or breakup. We follow radiation-damage usage in calling its
motion and kinetic energy its \emph{recoil}; in a material, the recoiling
residual is a PKA. Emitted light ions also recoil but are referred to separately
as light ions.} At the energies considered here, relativistic effects are
ignored. The recoil energy, that is, the kinetic energy of the residual nucleus,
is
\begin{equation}
  E_R = \frac{|\mathbf p_R|^2}{2M_R},
  \label{eq:recoil-energy}
\end{equation}
where $M_R$ is the residual nuclear mass. Applying \cref{eq:momentum} requires
determining the momenta of all other particles emitted in each event. When
recoil production is enabled, OpenMC obtains them for each neutron collision as
follows:
\begin{enumerate}
\item Select the reaction and sample the emitted particles whose distributions
are given in the processed data: the outgoing neutron used for transport, any
additional neutrons in reactions that emit several, and photons.
\item Construct the emitted light ions, whose distributions are absent from the
processed data.
\item Determine the residual momentum and energy from
\cref{eq:momentum,eq:recoil-energy}.
\item Create the residual and any emitted light ions as secondary particles.
\end{enumerate}

One goal of the initial implementation was to preserve existing transport
behavior, so enabling recoil production leaves the treatment of transported
neutrons unchanged. For a reaction that emits several neutrons, such as
$(n,2n)$, OpenMC's transport treatment banks copies of the sampled neutron with
the same energy and direction to reproduce the evaluated multiplicity, or scales
its weight when the yield is not an integer. These copies preserve the
single-neutron distribution and the multiplicity, but because they all share one
energy and direction, using them in \cref{eq:momentum} would give residual
momenta with unphysical correlations and, in some events, more total kinetic
energy than the reaction releases. To keep the transported neutrons unchanged,
the recoil reconstruction samples each additional neutron independently from the
same distribution.

Photons are emitted in many reactions, but their momentum is much smaller than
that of a neutron or light ion with comparable kinetic energy. OpenMC therefore
neglects photon momentum except in radiative capture, where photons are the only
emitted particles and, together with the incident neutron, determine the recoil
momentum. The additional neutrons and capture photons sampled for the
reconstruction are subject to the energy budget described below and are not
transported.

Because OpenMC constructs the products one at a time, each product must leave
enough energy for those that follow. To track the available energy, we number
the emitted particles $i=1,\dots,N$ in the order in which they are constructed
and call the system that remains after the first $i$ have been emitted state
$i$. State $i$ has momentum $\mathbf P_i=\pin-\sum_{j=1}^{i}\mathbf p_j$ and
mass $M_i=M_R+\sum_{j=i+1}^{N}m_j$, the sum of the ground-state masses of the
products it still contains, where $m_j$ is the mass of emitted particle $j$.
State~0 is the system before any emission, with $\mathbf P_0=\pin$; its mass
$M_0$ is the sum of the masses of all final products, because the rest-mass
difference between the initial and final particles enters through the energy
release $Q$. State $N$ is the residual, with $\mathbf P_N=\mathbf p_R$ and
$M_N=M_R$. The internal energy
of state $i$ is the energy available in its rest frame for the relative motion
of the products it contains and for excitation. Subtracting the kinetic energy
of its center-of-mass motion from the laboratory energy balance gives
\begin{equation}
  U_i = \Ein + Q - \sum_{j=1}^{i}E_j - \frac{|\mathbf P_i|^2}{2M_i} ,
  \label{eq:budget}
\end{equation}
where $\Ein$ is the incident neutron kinetic energy, $E_j$ is the laboratory
kinetic energy of emitted particle $j$, and $Q$ is the energy released by the
reaction, discussed in \cref{sec:q-values}. The initial internal energy is
\begin{equation}
  U_0 = \Ein + Q - \frac{|\pin|^2}{2M_0} .
  \label{eq:u0}
\end{equation}
OpenMC requires $U_i\ge0$ after every emission, so that the completed final
state assigns no more kinetic energy than the reaction provides.

OpenMC applies this constraint as it builds the final state, following the
steps listed above. The transported neutron is sampled first. In elastic and
inelastic scattering, it is the only emitted particle, the residual is its
momentum complement, and the constraint is not checked, so the transported
neutron is never altered. In other reactions, if the transported neutron
already makes $U_1$ negative, OpenMC creates no residual for the event.
Additional neutrons and capture photons are also sampled from their evaluated
distributions in the laboratory frame and are checked against
\cref{eq:budget}: an additional neutron $i$ that makes $U_i$ negative is
resampled (\cref{sec:multiparticle}), and capture photons are rescaled so that
the energy balance closes exactly (\cref{sec:capture}).

Light ions have no evaluated distributions in the processed data, so OpenMC
constructs each one in the rest frame of the emitting state with an energy that
satisfies the constraint. When particle $i+1$ is a light ion, state $i$ splits
into the ion and state $i+1$, and because the masses are additive,
$M_i=m_{i+1}+M_{i+1}$. In the rest frame of state $i$, the center-of-mass frame
denoted by the superscript ``cm'' (unlabeled quantities refer to the laboratory
frame), the ion and state $i+1$ carry equal and opposite momenta of magnitude
$p$, so their kinetic energies are $E_{i+1}^{\cmf}=p^2/(2m_{i+1})$ and
$p^2/(2M_{i+1})=(m_{i+1}/M_{i+1})E_{i+1}^{\cmf}$. Energy conservation in this
frame divides $U_i$ among these two kinetic energies and the internal energy of
state $i+1$:
\begin{equation}
  U_i = E_{i+1}^{\cmf} + \frac{m_{i+1}}{M_{i+1}}E_{i+1}^{\cmf} + U_{i+1} .
  \label{eq:cm-balance}
\end{equation}
The ion receives the most energy when $U_{i+1}=0$. Setting $U_{i+1}=0$ in
\cref{eq:cm-balance} and using $M_i=m_{i+1}+M_{i+1}$ gives the largest allowed
ion energy,
\begin{align}
  E_{\max}^{\cmf} &= \frac{U_i}{1+m_{i+1}/M_{i+1}} \nonumber\\
                  &= U_i\,\frac{M_{i+1}}{M_{i+1}+m_{i+1}} \nonumber\\
                  &= U_i\,\frac{M_{i+1}}{M_i} .
  \label{eq:emax}
\end{align}
OpenMC samples $E_{i+1}^{\cmf}\le E_{\max}^{\cmf}$, either from the surrogate of
\cref{sec:surrogate} or, for a two-body channel, by setting
$E_{i+1}^{\cmf}=E_{\max}^{\cmf}$. For the sampled ion energy, solving
\cref{eq:cm-balance} for $U_{i+1}$ gives the internal energy of state $i+1$,
\begin{equation}
  U_{i+1} = U_i - E_{i+1}^{\cmf}\left(1+\frac{m_{i+1}}{M_{i+1}}\right)
          = U_i - E_{i+1}^{\cmf}\,\frac{M_i}{M_{i+1}} ,
  \label{eq:uafter}
\end{equation}
which equals \cref{eq:budget} for state $i+1$. The ion's center-of-mass
momentum is transformed to the laboratory frame with a Galilean boost by the
velocity $\mathbf P_i/M_i$ of state $i$,
\begin{equation}
  \mathbf p_{i+1} = m_{i+1}\frac{\mathbf P_i}{M_i} + \mathbf p_{i+1}^{\cmf} ,
  \label{eq:boost}
\end{equation}
which gives $\mathbf P_{i+1}=\mathbf P_i-\mathbf p_{i+1}$ for the next emission.

After the last emission, state $N$ is the residual, so \cref{eq:budget} becomes
\begin{equation}
  E_x = U_N = \Ein + Q - \sum_{i=1}^{N} E_i - E_R .
  \label{eq:excitation}
\end{equation}
The energy $E_x$ is the part of the reaction energy not carried as kinetic
energy by any product. It is used only for bookkeeping; OpenMC creates no
excited secondary and simulates no later decay. For an exact two-body channel,
$E_x=0$ apart from roundoff.

\subsubsection{Reaction energy release}
\label{sec:q-values}

The energy release $Q$ in \cref{eq:budget,eq:u0,eq:excitation} depends on the
reaction and on the available evaluated data. ENDF File~3 supplies two evaluated
values: the mass-difference Q value, $Q_M$, and the reaction Q value, $Q_I$,
which also accounts for the excitation of a specified residual
level~\cite{endf102}. OpenMC reads $Q_M$, the excitation energy $E_T^*$ of a
metastable target above its ground state, and the residual-breakup flag used in
\cref{sec:inelastic} from optional attributes in its HDF5 nuclear data files.
For a metastable target, the ENDF-6 manual defines $Q_M$ with the ground-state
masses of the target and residual~\cite{endf102}. In evaluated files, however,
$Q_M$ for a metastable target includes $E_T^*$: every metastable evaluation in
ENDF/B-VIII.1~\cite{nobre2026}, JEFF-4.0~\cite{jeff40},
JENDL-5~\cite{iwamoto2023}, and TENDL-2025~\cite{koning2019} gives $Q_M\approx
E_T^*$ for inelastic scattering to the first excited level and to the continuum
(ENDF reaction numbers MT=51 and MT=91) whenever these reactions are present,
whereas the manual's definition gives zero. This practice follows the convention
described by Brown et al.~\cite{brown2006fete}. Some evaluations do not apply it
to every reaction: in six ENDF/B-VIII.1 evaluations for metastable targets, the
$Q_M$ given for $(n,2n)$ equals the ground-state value, without $E_T^*$.

OpenMC selects $Q$ according to the reaction type. Elastic scattering uses
$Q=0$, because the target nucleus remains in its initial state. Named discrete
levels whose residual remains intact, namely the inelastic levels (MT=51--90)
and the charged-particle levels (MT=600--848, excluding the continuum reactions
MT=649, 699, 749, and 799), use $Q_I$, which already includes the target and
residual excitations. All other supported reactions use evaluated $Q_M$,
including its target excitation, when it is available; otherwise, OpenMC
computes a mass-derived Q value from the ground-state masses of the target and
final products and adds $E_T^*$. These reactions include continuum inelastic
scattering (MT=91) and the continuum charged-particle reactions (MT=649, 699,
749, 799, and 849), which leave the residual in states above the last discrete
level, the summed charged-particle reactions (MT=103--107), radiative capture
(MT=102), multiparticle reactions such as $(n,2n)$, $(n,3n)$, $(n,n\alpha)$, and
$(n,np)$, and inelastic levels whose residual breaks up (MT=51--90 with a
breakup flag), for which $Q_I$ describes only the formation of the excited
intermediate nucleus.

\subsection{Reaction-specific treatments}
\label{sec:reactions}

The framework of \cref{sec:kinematics} determines the residual once the momenta
of all other emitted particles are known, but it does not specify how those
momenta are obtained. That depends on what the processed data provide, which
differs from one type of reaction to another. The following subsections describe
how the emitted particles are obtained for each type of reaction. When a
reaction emits light ions whose energies are not fixed by two-body kinematics,
their energies and directions come from the light-ion surrogate described in
\cref{sec:surrogate}. Reactions not covered below produce no residual or
light-ion secondaries: fission, for which fragment production is outside the
present scope; bound-atom thermal scattering described by $S(\alpha,\beta)$
data, which does not identify a single free recoiling nucleus; and reactions,
such as the lumped MT=5 channel, whose exclusive products cannot be inferred
from the processed data.

\subsubsection{Elastic scattering}
\label{sec:elastic}

For elastic scattering, the sampled outgoing neutron momentum $\pout$ defines
the momentum transfer $\mathbf q=\pin-\pout$. OpenMC assigns the recoiling
target nucleus the direction of $\mathbf q$ and the energy
\begin{equation}
  E_R = \frac{|\mathbf q|^2}{2M_T} ,
  \label{eq:elastic}
\end{equation}
which is the final kinetic energy of a target nucleus initially at rest. When
OpenMC samples target motion in its free-gas and resonance-scattering
treatments, the motion affects $\mathbf q$ through the sampled outgoing neutron,
and the moving nucleus's final laboratory energy and its change in energy, which
can be negative, both differ from \cref{eq:elastic}. OpenMC still assigns the
recoil the energy of \cref{eq:elastic}, which is the momentum-transfer energy
conventionally used in PKA and displacement models. The distinction has little
effect on radiation damage calculations. OpenMC samples target motion only at
low neutron energies: by default, below $400kT$ (about \qty{10}{\eV} at room
temperature) in the free-gas treatment and below \qty{1}{\keV} when resonance
scattering is enabled, where $k$ is the Boltzmann constant and $T$ the
temperature. Elastic recoils from such neutrons fall below the displacement
threshold energies used in damage models, such as \qty{40}{\eV} for iron and
\qty{55}{\eV} for tungsten~\cite{gilbert2018}, so the displacement damage comes
from recoils produced by higher-energy neutrons, for which the target is
effectively at rest.

\subsubsection{Inelastic scattering}
\label{sec:inelastic}

For discrete inelastic levels (MT=51--90) with an intact residual, the evaluated
outgoing neutron and \cref{eq:momentum} determine the residual momentum. The
level-specific kinematics fix the energy shared by the two products, and the
momentum of later de-excitation photons is neglected. Continuum inelastic
scattering (MT=91) uses the same momentum complement while allowing the
unresolved residual excitation to vary from event to event. The reconstruction
is exact relative to the processed neutron distribution.

An excited residual can decay by emitting a nuclear particle, so an inelastic
level does not always leave an intact residual. The ENDF LR flag identifies the
decay products~\cite{endf102}. An absent flag, LR=0, or photon-only decay
(LR=31) uses the intact-residual treatment above. OpenMC supports breakup into
one light ion and a daughter nucleus, indicated by LR=22, 28, 32, 33, and 34 for
alpha, proton, deuteron, triton, and helion emission; for example, inelastic
levels of $^7$Li that decay to a triton and an alpha particle have LR=33. The
treatment requires that the outgoing neutron be the only other product, so that
the remaining energy is shared by just the ion and the daughter; it is not
applied when the processed reaction also lists photons, which would indicate
that part of the energy is carried away by de-excitation. Breakup into more than
one light ion, such as the decay of excited $^{12}$C into three alpha particles,
is not supported because kinematics does not determine how the energy is divided
among three or more bodies. Breakup indicated for reactions other than inelastic
scattering is also not supported.

The general procedure of \cref{sec:kinematics} applies directly to breakup of
the residual. The sampled neutron is the first emitted particle, so the ion pair
is state~1, and the light ion is constructed as a two-body emission from it,
using the energy release of the complete reaction (\cref{sec:q-values}). Two
assumptions are needed because LR identifies the emitted particle but not the
daughter excitation or the correlated breakup directions. First, both daughters
are assumed to be in their ground states, so the ion receives the largest
allowed energy of \cref{eq:emax} and the daughter takes the remainder. Second,
the ion direction is sampled isotropically in the rest frame of the pair. If
$U_1<0$, or if the flag indicates an unsupported decay mode, OpenMC creates no
residual or light-ion secondaries for the event, and neutron transport continues
with the sampled neutron.

\subsubsection{Discrete charged-particle levels and other two-body channels}
\label{sec:discrete-charged}

Although the processed data contain no energy or angular distributions for the
light ions emitted in discrete charged-particle levels, two-body kinematics
fixes the ion energy, so these reactions do not require the light-ion surrogate.
The MT ranges 600--648, 650--698, 700--748, 750--798, and 800--848 identify the
emission of a proton, deuteron, triton, helion, or alpha particle that leaves
the residual in a named level. With $Q=Q_I$, the ion is the only emitted
particle and receives the largest allowed energy, $E_1^{\cmf}=U_0M_1/M_0$ from
\cref{eq:u0,eq:emax}, so the two products exhaust the available energy and the
evaluated level spacing is retained. Kinematics does not determine the emission
direction, so OpenMC samples it isotropically in the center-of-mass frame and
applies \cref{eq:boost}. Many evaluations use the same assumption: of the 10,914
discrete charged-particle levels in ENDF/B-VIII.1, 59\% have isotropic
center-of-mass angular distributions at every incident energy, and another 2\%
give no angular distribution. The emission angle still affects the laboratory
energies: emitting the ion forward, along the incident direction, raises its
laboratory energy and lowers the residual's by the same amount. Because the
residual's energy is much smaller than the ion's, an anisotropic angular
distribution changes the residual's mean energy much more in relative terms.

A summed charged-particle reaction (MT=103--107) can also leave the residual in
a single final state. For example, the $(n,t)$ and $(n,p)$ reactions on $^6$Li
produce $^4$He and $^6$He, respectively, which have no particle-bound excited
states~\cite{tilley1992,tilley2002}; if either nucleus remains intact, it is in
its ground state. ENDF/B-VIII.1 and JEFF-4.0 nevertheless give these reactions
as summed reactions (MT=105 and MT=103) with two-body distributions for the
light ion, although the ground-state levels (MT=700 and MT=600) would more
naturally describe a single final state. Because the processed data omit the ion
distribution, the MT number alone would send these reactions to the light-ion
surrogate, which would spread the ion energy over a continuum. OpenMC therefore
applies the same two-body treatment to a summed reaction whose exit channel
contains one ion and an intact $^4$He or $^6$He residual, provided that the
processed reaction contains no photon products and no residual breakup is
indicated. Like the discrete charged-particle levels, these reactions assume
isotropic center-of-mass emission.

\subsubsection{Multiple-neutron and mixed-particle emission}
\label{sec:multiparticle}

Reactions such as $(n,2n)$, $(n,3n)$, $(n,np)$, and $(n,n\alpha)$ emit several
particles. Processed data supply a single-neutron marginal distribution and a
multiplicity, without a joint distribution for the neutrons of one event. As
described in \cref{sec:kinematics}, the transported neutron is left unchanged,
and each additional neutron is sampled independently from the same marginal, so
the neutrons do not represent physical correlations within an event. A sample is
accepted only if the internal energy $U_i$ of \cref{eq:budget}, which already
excludes the translational energy of the products still to be emitted, remains
nonnegative; otherwise the neutron is resampled, up to a limited number of
attempts, after which OpenMC creates no residual for the event. Any light ions
are then emitted sequentially in the rest frame of the remaining system, using
the surrogate of \cref{sec:surrogate}. Their order is randomized so that no ion
systematically receives a larger share of the budget, and the energy, momentum,
mass, and nuclear identity of the remaining system are updated after each
emission with \crefrange{eq:cm-balance}{eq:boost}.

Independent sampling is one of several possible assumptions about how the
neutrons of one event are correlated. Chen compared $(n,2n)$ damage cross
sections computed with several such assumptions, including independent sampling
and the assumption that both neutrons share one energy, and found that they
agreed within 5\% below \qty{20}{\MeV}. Of these, Chen recommended independent
sampling as the most physically reasonable~\cite{chen2021n2n}.

\subsubsection{Radiative capture}
\label{sec:capture}

For radiative capture, the emitted particles in \cref{eq:momentum} are photons,
each with momentum of magnitude $E_\gamma/c$ for photon energy $E_\gamma$. The
processed data provide inclusive photon yields and energy-angle distributions,
generally without an event-by-event sequence of transitions. OpenMC rounds each
photon product's yield $y$ stochastically to an integer, $\lfloor y\rfloor$ or
$\lfloor y\rfloor+1$ with probability equal to the fractional part of $y$, and
samples the photon energies and directions independently. The independently
sampled photons generally do not satisfy energy conservation, so OpenMC
multiplies all photon energies and momenta by a common factor $\lambda$ chosen
to leave no unassigned energy. With $S$ and $\mathbf P_\gamma$ the total energy
and momentum of the unscaled photons, the residual momentum is
$\pin-\lambda\mathbf P_\gamma$, and setting $E_x=0$ in \cref{eq:excitation}
gives
\begin{equation}
  E_x = \Ein + Q - \lambda S - \frac{|\pin-\lambda\mathbf P_\gamma|^2}{2M_R} = 0 ,
  \label{eq:capture}
\end{equation}
a quadratic in $\lambda$ that is solved in a numerically stable form. The
scaling preserves the sampled multiplicity and directions but changes the photon
energies, so the inclusive photon-energy distributions are not exactly
preserved. When no photon is sampled, the residual receives the incident
momentum and the remaining energy stays in $E_x$. The reconstruction photons are
sampled separately from any photons created for transport. For a single photon,
the construction is the exact two-body solution within the nonrelativistic
kinematics used here; for several photons, the result depends on the assumed
independence and multiplicity model.

Sampling capture photons event by event avoids approximations and errors that
Chen identified in how processed-data workflows obtain capture recoil
energies~\cite{chen2022capture}. SPECTRA-PKA, which we compare with OpenMC in
\cref{sec:results-spectra}, assumes that a single photon carries the full
reaction energy, an assumption that Chen found overestimates the recoil energy.
NJOY computes an average recoil energy per capture from the photon yields and
energy spectra. The NJOY versions that Chen examined omitted the photon yield
when capture photons are stored in ENDF File~6, so equivalent photon data gave
different recoil energies depending on how they were stored; the error was
corrected in NJOY2016.70~\cite{njoy201670}. Even with the yield included, an
average recoil energy does not determine damage responses with a displacement
threshold, which depend on the distribution of recoil energies. The method
described above samples the evaluated multiplicities and photon spectra in each
event, so it produces a distribution of recoil energies that includes the
partial cancellation of photon momenta. However, this treatment is also an
approximation; the photons are sampled independently from inclusive
distributions, so each sampled set lacks the energy and angular correlations of
a physical de-excitation cascade. Representing these correlations would require
event-level cascade data such as those developed by Chimanski et
al.~\cite{chimanski2026}.

\subsection{Light-ion surrogate}
\label{sec:surrogate}

The processed data omit the energy-angle distributions of emitted light ions.
Two-body kinematics fixes the ion energy for discrete charged-particle levels
(\cref{sec:discrete-charged}), but not in continuum (MT=649, 699, 749, 799, and
849) and summed charged-particle (MT=103--107) reactions, where the residual can
be left in a range of excitation energies, or in multiparticle reactions, where
several products share the available energy. The residual momentum in
\cref{eq:momentum} still requires the momentum of each light ion, so these
reactions need a distribution from which to sample it. Rather than adding
charged-particle distributions to its data libraries, OpenMC samples the ion
energy and direction from a surrogate model fitted to evaluated charged-particle
distributions, so existing libraries can be used unchanged.
\Cref{sec:surrogate-model} presents the model and its physical basis, and
\cref{sec:fitting} describes the fitting data and procedure and gives the
resulting coefficients.

\subsubsection{Energy and angular distributions}
\label{sec:surrogate-model}

The first decision in constructing a surrogate for the light-ion energy
distribution is its functional form. A generic flexible model, such as a neural
network, could be fitted to the evaluated spectra, but physics already limits
the plausible forms: the spectrum must vanish at zero energy and at the
kinematic endpoint, and emission of charged ions is suppressed below the Coulomb
barrier. Moreover, most evaluated charged-particle spectra are themselves
calculated with nuclear reaction model codes, such as TALYS, that combine
statistical, pre-equilibrium, and direct emission~\cite{koning2012}. We
therefore base the energy distribution on statistical emission theory, which
gives a compact form whose factors have physical meaning. In the
Weisskopf--Ewing model~\cite{weisskopf1940}, the probability of emitting a light
ion with center-of-mass kinetic energy $E$ is
\begin{equation}
  P(E)\,\mathrm dE \propto E\,\sigma_{\mathrm{inv}}(E)\,\rho_D(E_D^*)\,\mathrm dE ,
  \label{eq:weisskopf}
\end{equation}
where $\sigma_{\mathrm{inv}}$ is the cross section for the inverse reaction in
which the daughter absorbs the ion, and $\rho_D$ is the density of daughter
states at the excitation $E_D^*$ remaining after emission. The factor $E$ arises
from phase space and detailed balance. OpenMC computes neither the inverse cross
section nor a daughter level density. It retains the factor $E$ and replaces the
other two factors with empirical ones, giving the probability density of the
center-of-mass ion energy
\begin{equation}
  f(E) \propto E\,T_C(E)\left(1-\frac{E}{\Emaxshape}\right)^{\fit{\nu}},
  \qquad 0<E<\Emaxevent ,
  \label{eq:surrogate}
\end{equation}
where $T_C$ is a dimensionless Coulomb-suppression factor, $\nu$ is a fitted
exponent, $\Emaxshape$ sets the shape of the spectrum, and $\Emaxevent$ limits
sampling to the current event budget. Coefficients fitted to evaluated data
(\cref{sec:fitting}) are shown in orange in this and the following equations.

Inverse reactions involving a charged ion are strongly suppressed when the ion
has too little energy to overcome the Coulomb repulsion of the daughter.
Statistical models usually describe that suppression with optical-model
transmission coefficients, but a barrier model captures its leading low-energy
behavior~\cite{alexander1990}. Tunneling through a Coulomb potential gives the
Gamow factor $\exp[-2\pi\eta(E)]$~\cite{gamow1928}, with Sommerfeld parameter
\begin{equation}
  \eta(E) = \alpha Z_bZ_D\sqrt{\frac{m_{\mathrm{red}}c^2}{2E}},
  \qquad m_{\mathrm{red}}=\frac{m_bM_D}{m_b+M_D},
  \label{eq:sommerfeld}
\end{equation}
where $\alpha$ is the fine-structure constant, $Z_b$ and $Z_D$ are the atomic
numbers of the ion and daughter, $M_D$ is the daughter mass, and
$m_{\mathrm{red}}$ is the reduced mass. The barrier height at the touching
radius is approximately
\begin{equation}
  V_C = \frac{\alpha\hbar c\,Z_bZ_D}{\fit{r_0}\left(A_b^{1/3}+A_D^{1/3}\right)},
  \label{eq:barrier}
\end{equation}
where $\hbar$ is the reduced Planck constant, $A_b$ and $A_D$ are the mass
numbers, and $r_0$ is an effective radius coefficient. OpenMC uses the smooth
factor
\begin{equation}
  T_C(E) = \Bigl\{1+\exp\bigl(2\pi\fit{g}\,[\eta(E)-\eta(V_C)]\bigr)\Bigr\}^{-1},
  \label{eq:tc}
\end{equation}
which equals one half at $E=V_C$, suppresses emission below the barrier, and
approaches one above it. The fitted coefficient $g$ scales the idealized
Coulomb exponent to compensate empirically for effects that a one-dimensional
barrier omits, so \cref{eq:tc} is a WKB-inspired empirical factor.
OpenMC evaluates $\ln T_C$ directly to avoid overflow far below the barrier.

The last factor in \cref{eq:surrogate} replaces the daughter level density. The
more energy the ion takes, the less excitation remains in the daughter, and the
fewer daughter states are accessible. In the simplest models of pre-equilibrium
emission, the density of states with a fixed number of excitations varies as a
power of the excitation energy~\cite{ericson1960,williams1971}. For a channel
that emits only this ion, the daughter excitation is proportional to
$\Emaxshape-E$, which gives the factor $(1-E/\Emaxshape)^{\nu}$ after
normalization; it vanishes when the ion takes all of the available energy. The
exponent $\nu$ is fitted rather than taken from these models. Because evaluated
spectra combine compound, pre-equilibrium, and direct emission, $\nu$ represents
their combined energy dependence with one coefficient.

The two energy limits in \cref{eq:surrogate} play different roles: $\Emaxshape$
sets the shape of the spectrum, and $\Emaxevent$ truncates it. The shape scale
is the largest energy the ion could have at the given incident energy, which it
would reach if it were the only particle emitted and the daughter were left in
its ground state. It is \cref{eq:emax} for that single-ion channel, with the Q
value obtained from ground-state masses plus $E_T^*$, so it depends only on the
incident energy, the target nuclide, and the ion species. The event limit is the
largest energy the ion can take in the event being reconstructed. It is
\cref{eq:emax} evaluated with the internal energy $U_i$ remaining in that event,
which excludes the energy carried by earlier products, such as the neutron in an
$(n,n\alpha)$ reaction. In continuum reactions, the residual must also be left
above the last discrete level, so OpenMC subtracts the minimum residual
excitation $E_{R,\min}^*=Q_M-Q_I$ from $U_i$ before applying \cref{eq:emax}.
OpenMC truncates \cref{eq:surrogate} at $\Emaxevent$ and renormalizes it rather
than rescaling it to the narrower range, so the spectrum shape does not depend
on what else is emitted in the event. The shape scale is normally the larger of
the two. When it is smaller, for example because a required mass is unavailable,
OpenMC raises it to the event limit so that the last factor in
\cref{eq:surrogate} remains defined.

The angular distribution requires less construction. Evaluations tabulate
light-ion energy spectra point by point, so the energy model had to be built
from physical considerations, but evaluated angular distributions nearly all
follow one established form. In the three libraries used for fitting
(\cref{sec:fitting}), 97\% of the light-ion angular distributions for continuum
and summed charged-particle reactions use the Kalbach--Mann representation (ENDF
File~6, LANG=2)~\cite{kalbach1988,endf102},
\begin{equation}
  f(\mu) = \frac{a}{2\sinh a}\bigl[\cosh(a\mu)+r\sinh(a\mu)\bigr],
  \label{eq:kalbach}
\end{equation}
where $\mu$ is the cosine of the center-of-mass emission angle relative to the
incident neutron direction, $a$ is the angular slope, and $r$ is the
pre-equilibrium fraction. The even term describes forward--backward symmetric
emission, and the odd term introduces a forward bias. Each of these
distributions tabulates $r$ as a function of outgoing energy and computes $a$
from Kalbach's 1988 systematics, which depend on the entrance and exit channel
energies and on liquid-drop separation energies~\cite{kalbach1988}. OpenMC
therefore adopts the same form, with slope $a=\fit{s_a}\,a_{\mathrm{K88}}$,
where $a_{\mathrm{K88}}$ is the 1988 systematics and $s_a$ is a fitted
multiplier. The processed data do not retain $r$. Fast ions are more likely to
escape before the nucleus equilibrates and therefore retain more memory of the
incident direction, and pre-equilibrium emission generally becomes more
important with increasing incident energy~\cite{kalbach1988,koning2012}. OpenMC
models the log odds of $r$ as a linear function of dimensionless reaction
variables,
\begin{equation}
  \ln\frac{r}{1-r} = \fit{c_0} + \fit{c_1}x + \fit{c_2}\ln\!\left(1+\frac{\Ein}{E_0}\right)
    + \fit{c_3}A_D^{-1/3} + \fit{c_4}\frac{N_D-Z_D}{A_D},
  \label{eq:logistic}
\end{equation}
where $x=E/\Emaxshape$ is the outgoing-energy fraction, $E_0$ is a fixed energy
scale, and $N_D$ is the daughter neutron number. The logistic form keeps $0<r<1$
for any coefficients. The $x$ term allows faster ions to be more forward peaked.
The logarithmic term lets $r$ increase with incident energy, nearly linearly
below $E_0$ and more slowly above it. We set $E_0=\qty{10}{\MeV}$ rather than
fitting it because, above about this incident energy, a significant fraction of
the emitted particles leave before the nucleus equilibrates~\cite{koning2012}.
The $A_D^{-1/3}$ and neutron-excess terms let $r$ depend on the size and
composition of the daughter. Ions emitted after the nucleus equilibrates are
slow, so the Coulomb barrier suppresses them more strongly in heavier nuclei. In
neutron-rich nuclei, neutrons are more weakly bound and protons more tightly
bound, which further favors neutron emission over charged-particle emission from
the equilibrated nucleus. In both cases, a larger share of the light ions comes
from pre-equilibrium emission. Each term thus reflects a physically expected
trend, but the linear form of \cref{eq:logistic} is empirical.

To sample an ion energy,
OpenMC evaluates the logarithm of \cref{eq:surrogate} on a fixed
64-interval tabulation of $[0,\Emaxevent]$, forms the cumulative distribution,
and inverts it. The cost per ion is therefore fixed and independent of the
width of the spectrum. OpenMC then samples $\mu$ from \cref{eq:kalbach}
and a uniform azimuth, and applies the laboratory transformation and budget
updates of \cref{sec:kinematics}.

\subsubsection{Coefficient fitting}
\label{sec:fitting}

The coefficients were fitted to evaluated charged-particle distributions from
ENDF/B-VIII.1~\cite{nobre2026}, JEFF-4.0~\cite{jeff40}, and
TENDL-2025~\cite{koning2019}. Each fitted distribution is an evaluated
center-of-mass energy or angular distribution for a specific library, target
nuclide, reaction, light-ion species, and incident energy. A nuclide evaluated
independently in more than one library therefore contributes a distribution from
each, but an identical evaluation adopted by several libraries was counted once.
Because these are evaluated distributions, the fit inherits the modeling
assumptions of the evaluations. For each reaction, we selected the evaluated
incident-energy nodes nearest to 1, 2, 3, 4, 5, 6.5, 8, 10, 12, 14, 16, 18, and
\qty{20}{\MeV}, without interpolating between nodes. Continuum and summed
charged-particle reactions were fitted as separate distributions. Named discrete
levels, evaluated two-body distributions, and the ground-state summed
charged-particle reactions of \cref{sec:discrete-charged} use two-body
kinematics at runtime and were excluded.

For each energy distribution, \cref{eq:emax} defines $\Emaxshape$ and
$\Emaxevent$ from the mass-derived ground-state Q value plus target excitation,
with $E_{R,\min}^*$ reserved in $\Emaxevent$ for continuum charged-particle
reactions. The runtime calculation uses evaluated $Q_M$ when available
(\cref{sec:q-values}), so the fitting and runtime event limits differ where
$Q_M$ differs from the mass-derived value. Each evaluated spectrum was compared
with its event limit, because probability above $\Emaxevent$ implies more energy
than the reaction makes available. A small excess can arise simply because the
last tabulated outgoing energy lies slightly beyond the limit, so spectra with
at most $10^{-3}$ of their probability above $\Emaxevent$ were truncated at the
limit and renormalized. Spectra with larger excesses were excluded from the fit.
The energy fit used the remaining 18,470 distinct spectra for 387 ground-state
nuclides. The angular fit used 15,839 angular distributions from continuum and
summed charged-particle reactions for 380 nuclides, after excluding
distributions that are isotropic at every outgoing energy and therefore carry no
information about angular trends. In the evaluated Kalbach--Mann distributions,
$r$ generally increases with outgoing energy, as expected because faster ions
are more likely to be emitted before equilibrium. Yet many distributions drop
abruptly to $r=0$ at their highest outgoing energies, sometimes where the energy
distribution retains substantial probability, whereas otherwise similar
distributions retain nonzero $r$ over the same energies. The drop is likely an
artifact of how these evaluations were generated, although this has not been
confirmed for individual evaluations, so the fit excluded these zero values.
Because ENDF does not flag them, their exclusion is an interpretation of the
evaluated data and a source of model uncertainty.

Each distribution received a weight $w\propto\sqrt{\max(\sigma,10^{-6}~\mathrm{b})}$,
where $\sigma$ is the evaluated reaction cross section at the incident node.
This weighting limits domination by the largest channels without giving
microbarn and barn-scale channels equal influence. The loss for one energy
distribution is
\begin{equation}
  \mathcal L_E = \frac{1}{\Emaxevent}\int_0^{\Emaxevent}
    \bigl|F_\theta(E)-F_{\mathrm{eval}}(E)\bigr|\,\mathrm dE
    + 0.25\,\delta_1^2 + 0.10\,\delta_2^2,
  \qquad
  \delta_k = \ln\frac{\langle E^k\rangle_\theta}{\langle E^k\rangle_{\mathrm{eval}}},
  \label{eq:energy-loss}
\end{equation}
where $F_\theta$ and $F_{\mathrm{eval}}$ are the model and evaluated cumulative
distributions and $\langle E^k\rangle$ denotes the $k$th energy moment. The
first term, a Wasserstein distance divided by the event limit, makes spectral
shape the primary criterion; the moment terms penalize bias in the mean and
spread. At each outgoing-energy node of an angular distribution, the loss is
\begin{equation}
  \mathcal L_\Omega = \int_{-1}^{1}\bigl|F_\theta(\mu)-F_{\mathrm{eval}}(\mu)\bigr|\,\mathrm d\mu
    + 2\bigl(\langle\mu\rangle_\theta-\langle\mu\rangle_{\mathrm{eval}}\bigr)^2 ,
  \label{eq:angular-loss}
\end{equation}
and node losses are weighted by the probability of their outgoing-energy
intervals. The energy and angular coefficients minimize the weighted means of
\cref{eq:energy-loss,eq:angular-loss}, respectively.

The minimizations used the bounded quasi-Newton L-BFGS-B method~\cite{byrd1995},
as implemented in SciPy~\cite{virtanen2020}, in scaled coordinates. For the
energy coefficients, the bounds were $\qty{1}{\femto\metre}\le
r_0\le\qty{3}{\femto\metre}$ and $0.05\le g,\nu\le5$; two deterministic starting
points converged to the same minimum, and no coefficient reached a bound.
\Cref{tab:coefficients} lists the fitted coefficients, a single set shared by
all target nuclides and ion species. To check that runtime sampling reproduces
the fitted model, OpenMC sampled 20,000 energies for each of 309 cases selected
from the fitted distributions and from lower incident energies. The sampled
cumulative distributions agreed with the 64-interval tabulation within a
simultaneous 1\% sampling bound, with a largest difference of 0.013, and the
tabulation differed from the finely resolved model distribution by at most
0.009.

\begin{table}[tb]
\centering
\caption{Coefficients of the light-ion surrogate.}
\label{tab:coefficients}
\begin{tabular}{llll}
\toprule
Coefficient & Value & Equation & Role \\
\midrule
$r_0$ & \qty{1.43163970}{\femto\metre} & \eqref{eq:barrier} & Effective radius for the Coulomb barrier \\
$g$ & 0.45709436 & \eqref{eq:tc} & Scale on the WKB-inspired exponent \\
$\nu$ & 1.12661746 & \eqref{eq:surrogate} & Exponent of the remaining-energy factor \\
$c_0$ & $-8.42909$ & \eqref{eq:logistic} & Intercept \\
$c_1$ & 4.89255 & \eqref{eq:logistic} & Outgoing-energy fraction \\
$c_2$ & 9.85086 & \eqref{eq:logistic} & Incident-energy dependence \\
$c_3$ & $-7.85305$ & \eqref{eq:logistic} & Daughter-size dependence \\
$c_4$ & 5.69894 & \eqref{eq:logistic} & Daughter neutron excess \\
$s_a$ & 0.99102 & \eqref{eq:kalbach} & Multiplier on Kalbach's 1988 slope \\
\bottomrule
\end{tabular}
\end{table}

\subsection{Production scoring and PKA spectra}
\label{sec:scoring}

Each residual nucleus or light ion is created with the statistical weight of the
reaction that produced it. A production tally accumulates these weights in bins
defined by the birth properties, after which the particle is removed because
OpenMC does not transport ions. The resulting spectra therefore describe
particle production. Binning by nuclear identity and kinetic energy gives
species-resolved PKA spectra, and combining these bins with filters on the
parent nuclide, reaction channel, and cell, material, or mesh separates the
contributions by reaction and region. Direction and time can be retained when
needed.

\section{Results}
\label{sec:results}

To assess the implementation, we addressed three questions: how well do OpenMC's
recoil distributions match those implied by the evaluated nuclear data, how well
do they match recoil spectra from the established NJOY and SPECTRA-PKA workflow,
and how much do recoil production and scoring add to the computational cost of a
transport calculation? \Cref{sec:results-reactions} addresses the first by
comparing OpenMC's recoil and light-ion distributions with references
constructed from evaluated emission data from the ENDF/B-VIII.1 library, and
\cref{sec:results-stored} tests the recoil distributions stored in those
evaluations, which processing workflows use directly. \Cref{sec:results-spectra}
addresses the second by comparing PKA spectra for 316L stainless steel and
tungsten with those from the NJOY and SPECTRA-PKA workflow, and
\cref{sec:results-cost} addresses the third by measuring execution time and
memory with and without recoil production and PKA tallies.

\subsection{Recoil comparisons against evaluated emission data}
\label{sec:results-reactions}

The first study assesses how closely the OpenMC methods reproduce the recoil and
light-ion distributions implied by evaluated nuclear data. Where the evaluated
data describe every emitted particle, the comparison checks that OpenMC
correctly computes the recoil from conservation of momentum and energy. Where
the data omit some of them, such as the light ions in continuum reactions, it
shows how the modeled emission affects the recoil distributions. These
reaction-level comparisons establish where agreement is close and where it is
limited before \cref{sec:results-spectra} examines spectra in a full material,
in which the material composition and the neutron spectrum determine which
reactions matter.

In an OpenMC transport calculation, reactions are selected in proportion to
their cross sections, so reactions with small cross sections would produce too
few recoils for a meaningful comparison. We therefore wrote a standalone
program, linked to the OpenMC library, that calls the same elastic scattering,
inelastic scattering, and absorption routines used in transport for a specified
nuclide, reaction, and incident energy. Bypassing transport and reaction
selection gives every possible reaction the same number of samples regardless of
its cross section, while preserving the physics treatments that OpenMC applies
during transport. We applied it to the ENDF/B-VIII.1 library~\cite{nobre2026}
processed for OpenMC together with the raw evaluations from which it was
processed. The comparisons covered 557 target nuclides at incident energies of
\qtylist{1;5;14}{\MeV}. Each supported reaction that is energetically possible
at the incident energy was sampled $10^5$ times, excluding summed reactions
whose components are sampled separately. Of the 85,554 combinations of reaction
and incident energy, 24,659 were below threshold and 876 were outside the
supported scope, including 273 for fission and 519 for reactions without a
supported exclusive exit channel, such as MT=5.

Reference distributions were constructed by a separate program that reads the
raw evaluations directly and does not use OpenMC's nuclear data classes, so an
error in OpenMC's handling of the data would not also appear in the reference.
How the program obtains the residual depends on the reaction. For elastic
scattering, discrete levels, and evaluated two-body charged-particle
distributions, it applies two-body kinematics to the evaluated angular
distribution. For continuum inelastic scattering and for continuum and summed
charged-particle reactions, it integrates over the evaluated energy--angle
distribution of the emitted particle and obtains the residual by momentum
balance. These references are computed by numerical integration rather than by
sampling. Because OpenMC samples processed neutron distributions while the
references use the raw evaluations, the neutron comparisons also include
differences introduced by processing.

For multiparticle reactions, the evaluations give the distribution of each
emitted particle separately. Inferring the recoil by momentum balance would then
require an assumption about how the emitted particles are correlated, and the
simplest assumption, independent emission, is the one OpenMC makes, so such a
reference could not reveal an error in that assumption. Multiparticle reactions
are therefore compared with the recoil distribution stored in the evaluation,
where one is given; an evaluator can derive it from a reaction model that
includes those correlations. To examine the stored distributions themselves
(\cref{sec:results-stored}), the program also builds a momentum-balance recoil
for multiparticle reactions by sampling every emitted particle independently
from its evaluated distribution, using $2\times10^5$ samples, and rejecting
complete final states that exceed the energy budget.

Radiative capture is not included in the comparisons. Almost all evaluations
give only the inclusive yields and energy--angle distributions of the capture
photons, not recoil distributions or the set of photons emitted in each event.
The recoil depends on the vector sum of the photon momenta in each event, and
there is no unique way to combine photons sampled from these marginal
distributions. The evaluations therefore do not imply a reference recoil
distribution against which OpenMC's approach (\cref{sec:capture}) could be
tested.

At incident energies where the reaction is open, some evaluations store a
placeholder outgoing distribution for an emitted particle: a unit-area spike at
zero energy, typically between \num{0} and \qty{e-5}{\eV}. A reference that
interpolates toward such a distribution reflects the placeholder rather than the
emitted particles, so comparisons whose references use one were excluded. Some
stored recoil distributions are also reused without change over a wide range of
incident energies. A physical recoil distribution cannot stay the same over such
a range, because the kinetic energy the residual receives from the motion of the
center of mass alone is proportional to the incident energy. We therefore
excluded any stored distribution identical to the one stored at an incident
energy 1.5 or more times lower. After these exclusions, and omitting reactions
for which no usable reference could be constructed and the multiparticle
comparisons without a stored recoil distribution, the survey contains 56,431
recoil comparisons and 27,448 comparisons of emitted light-ion distributions.

\subsubsection{Mean recoil energies}
\label{sec:results-means}

Both distributions in a comparison are binned on a common grid of 300
logarithmic intervals covering the full distribution and normalized to unit
probability. With $p_i$ and $q_i$ the OpenMC and reference probabilities in bin
$i$ and $c_i=\sqrt{e_ie_{i+1}}$ the geometric center\footnote{The geometric
center is the midpoint of a logarithmic bin in $\ln E$. Each bin spans an energy
ratio of only about 1.05--1.06, so geometric and arithmetic centers differ by
less than 0.05\%, and because both distributions use the same centers, the
choice has a negligible effect on $\delta_E$.} of a bin with edges $e_i$ and
$e_{i+1}$, the binned mean energies are
\begin{equation}
  \bar E_{\mathrm{OpenMC}} = \sum_i p_ic_i , \qquad
  \bar E_{\mathrm{ref}} = \sum_i q_ic_i ,
  \label{eq:binned-means}
\end{equation}
and the mean-energy error is
\begin{equation}
  \delta_E = \frac{\bar E_{\mathrm{OpenMC}}}{\bar E_{\mathrm{ref}}}-1 .
  \label{eq:mean-error}
\end{equation}
Each comparison covers a single product of a given reaction at a given incident
energy and has equal weight, independent of the cross section.

\begin{figure}[pos=tbp]
\centering
\includegraphics[width=84mm]{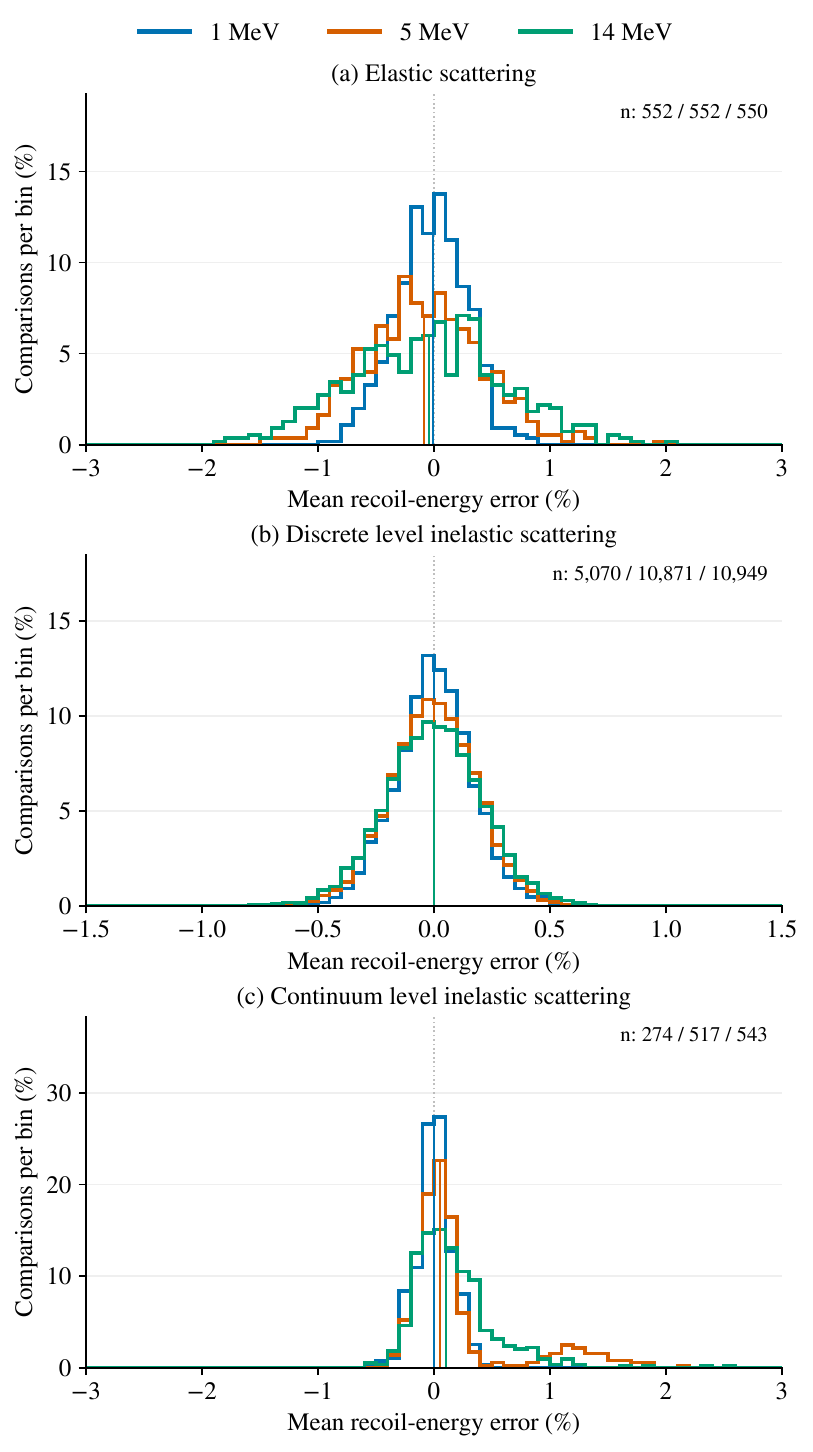}
\caption{Mean recoil energy errors for (a) elastic scattering, (b) discrete
level inelastic scattering, and (c) continuum level inelastic scattering in
ENDF/B-VIII.1 at \qtylist{1;5;14}{\MeV}, as calculated by \cref{eq:mean-error}.
Thin vertical lines mark the median error at each incident energy. Annotations
list the number of comparisons at each incident energy.}
\label{fig:recoil-neutron}
\end{figure}

\Cref{fig:recoil-neutron} shows histograms of the mean recoil-energy errors for
elastic, discrete level inelastic, and continuum level inelastic scattering,
with one curve for each incident energy. Elastic and inelastic scattering agree
closely across the library. All elastic comparisons lie within 2.1\%. All
discrete level inelastic comparisons lie within 1\%. Of the continuum inelastic
comparisons, all but one lie within 5\%; the exception is $^{199}$Hg at
\qty{1}{\MeV}, at $-5.4\%$. Because OpenMC's residual is the exact momentum
complement of the processed outgoing neutron, the remaining differences arise
from finite sampling, from the representation of the evaluated neutron laws in
the processed library, and from binning. The scatter in the elastic and discrete
inelastic errors is consistent with OpenMC's sampling uncertainty: the errors
divided by their standard errors are distributed as expected for random noise.
The elastic errors are larger because forward-peaked elastic angular
distributions concentrate most recoils at low energy, which makes the sampled
mean recoil energy less certain. In contrast, a minority of continuum inelastic
comparisons at \qtylist{5;14}{\MeV} show positive errors of up to 2.6\%, beyond
sampling noise. Where tested, independent sampling of the processed neutron
tables reproduces OpenMC's mean recoil energies, so these differences come from
the processed representation of the neutron distributions, such as OpenMC's
selection of the angular distribution at the nearest tabulated outgoing energy,
rather than from the recoil reconstruction. The same holds for the $^{199}$Hg
outlier.

\begin{figure}[pos=tbp]
\centering
\includegraphics[width=84mm]{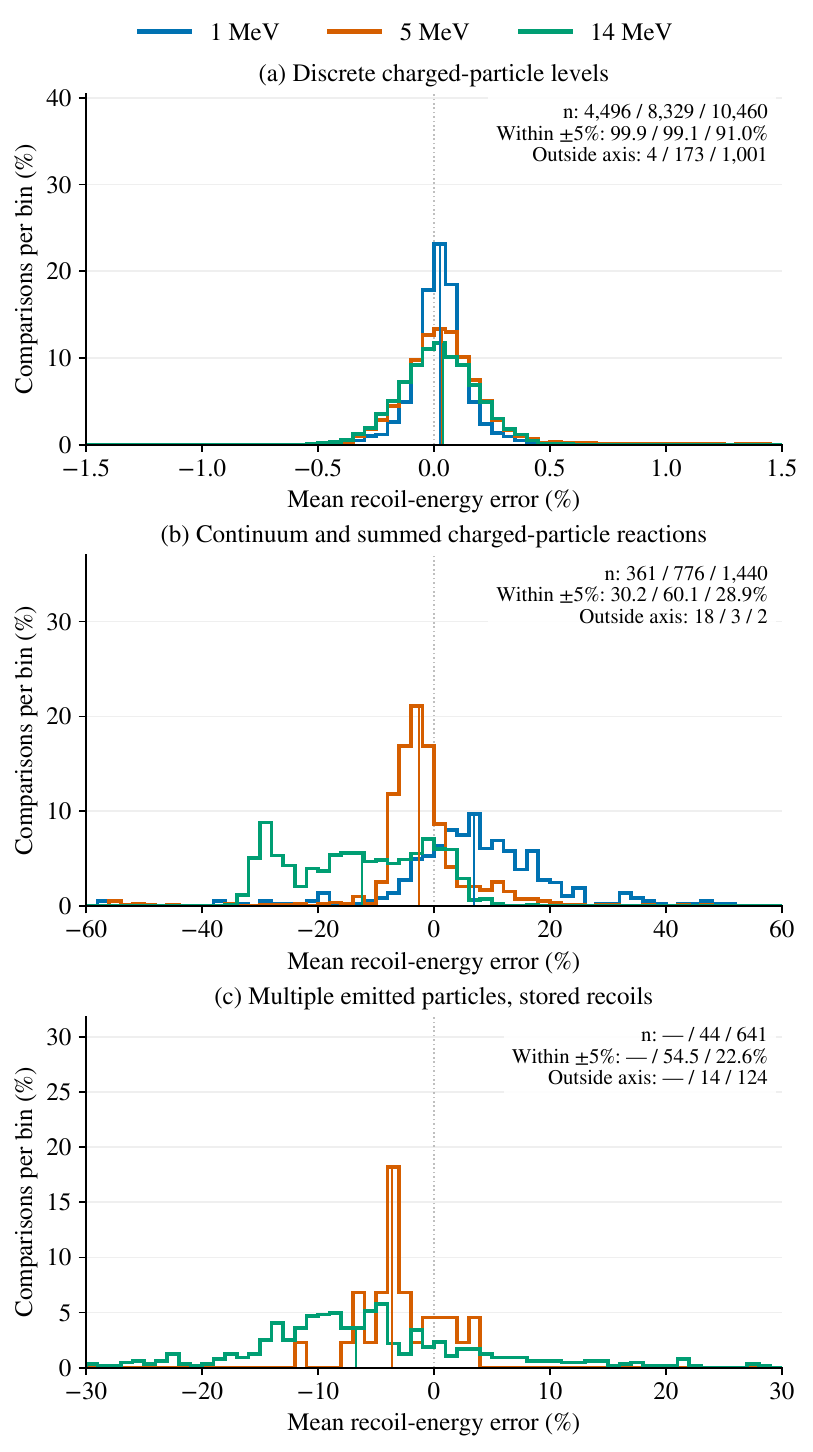}
\caption{Mean recoil energy errors for (a) discrete charged-particle levels, (b)
continuum and summed charged-particle reactions, and (c) multiple emitted
particles in ENDF/B-VIII.1. Panels (a) and (b) use momentum-balance references;
panel (c) uses the recoil distributions stored in the evaluations. Annotations
list the number of comparisons, the percentage within 5\%, and the number
outside the plotted range for each incident energy. Thin vertical lines mark the
median error at each incident energy.}
\label{fig:recoil-charged-multiparticle}
\end{figure}

\Cref{fig:recoil-charged-multiparticle} shows the same histograms for discrete
charged-particle levels, continuum and summed charged-particle reactions, and
multiparticle reactions, for which emission energies, directions, or
correlations must be modeled. For discrete charged-particle levels, about 90\%
or more of the comparisons at each incident energy lie within 0.5\%. The
light-ion mean energies agree more closely still, with median absolute errors of
at most 0.006\%, consistent with the exact two-body energy assignment. The tail
of positive recoil errors at \qty{14}{\MeV}, which places 891 comparisons beyond
$+10\%$, arises from the assumption of isotropic emission: when the reference
substitutes isotropic emission for the evaluated angular distribution, every
discrete-level comparison lies within 1\%. The positive sign indicates that the
evaluated distributions favor forward ion emission, which lowers the mean recoil
energy (\cref{sec:discrete-charged}).

Continuum and summed charged-particle reactions---which use the surrogate for
both energy and angle---show the broadest distributions, as expected, with
median errors between $-12\%$ and $+7\%$. For the light ions themselves, the
median absolute errors in mean energy are 11.2\%, 4.1\%, and 5.4\%. Differences
in the recoil can arise from either the modeled ion energies or the modeled
angles. To separate the two, we also compared OpenMC with references that keep
the evaluated ion energies but use OpenMC's angular distributions, so that only
the energy treatment differs. At \qty{14}{\MeV}, these references reduce the
median absolute recoil error from 12.5\% to 1.4\% and place 92.3\% of
comparisons within 5\%, so the angular treatment accounts for most of the bias
at \qty{14}{\MeV}. At \qty{1}{\MeV}, the median absolute error changes only from
9.1\% to 9.2\%, so the differences arise mainly from the modeled ion energies.
The evaluated angular distributions include the abrupt drops of the
Kalbach--Mann fraction $r$ to zero at the highest outgoing energies that were
excluded from the angular fit (\cref{sec:fitting}). Setting $r=0$ removes the
forward bias of ion emission and therefore raises the recoil energy, so these
drops act in the same direction as the bias at \qty{14}{\MeV}. If they are
evaluation errors, as suspected, part of that bias reflects the evaluations
rather than the surrogate.

For multiparticle reactions, panel (c) in
\cref{fig:recoil-charged-multiparticle} compares OpenMC with the recoil
distributions stored in the evaluations. At \qty{14}{\MeV}, OpenMC's mean recoil
energies lie below the stored values by a median of 6.7\%, and 22.6\% of the 641
comparisons agree within 5\%. For $(n,2n)$, the multiparticle reaction most
likely to matter in applications, the median difference is $-3.9\%$ and 45\% of
the 143 comparisons agree within 5\%; $(n,np)$ and $(n,n\alpha)$ show median
differences of $-12.2\%$ and $-9.0\%$. At \qty{5}{\MeV}, the median difference
is $-3.6\%$ for 44 comparisons, and only six stored distributions remain at
\qty{1}{\MeV}. These differences combine the effect of OpenMC's independence
assumption, which neglects correlations among the emitted particles, with errors
in the stored distributions themselves. \Cref{sec:results-stored} shows that
stored distributions are often inconsistent with the emission data in the same
evaluations, so these comparisons alone do not establish an error in OpenMC's
treatment. The comparisons above are conditional on a residual being produced.
For multiparticle reactions, OpenMC creates no residual when it cannot sample
additional particles that fit within the energy budget
(\cref{sec:multiparticle}), which lowers the PKA yield without changing the
spectrum of the residuals that are produced. Of the 2,151 sampled combinations
of multiparticle reaction and incident energy, 66 produced a residual in fewer
than 99\% of attempts; the lowest fraction was 57.5\%, for $^{15}$N$(n,n\alpha)$
at \qty{14}{\MeV}.

\subsubsection{Recoil energy distributions}
\label{sec:results-distributions}

\begin{figure}[pos=tbp]
\centering
\includegraphics[width=\linewidth]{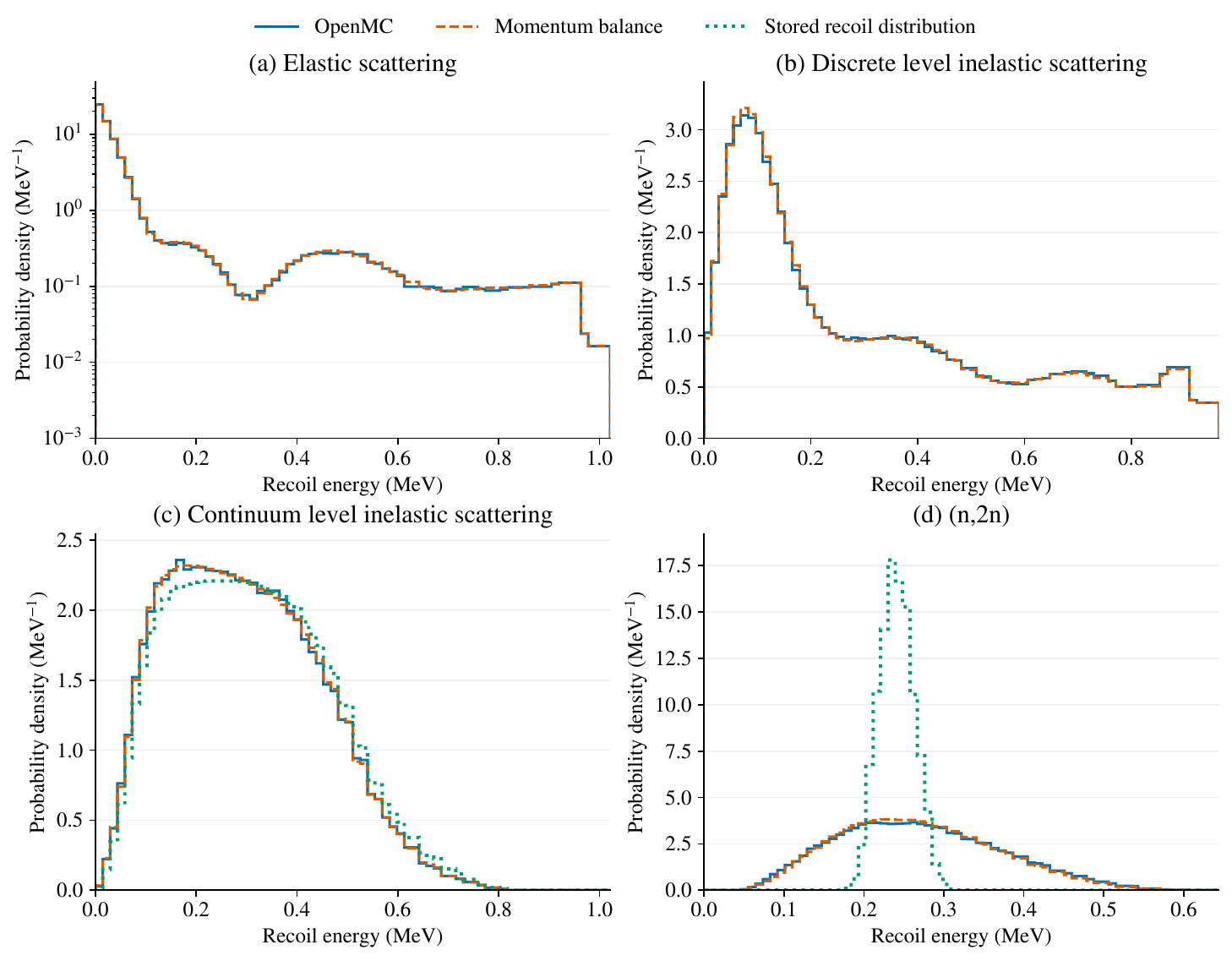}
\caption{Recoil energy distributions for $^{56}$Fe at \qty{14}{\MeV}.}
\label{fig:neutron-spectra}
\end{figure}

\begin{figure}[pos=tbp]
\centering
\includegraphics[width=\linewidth]{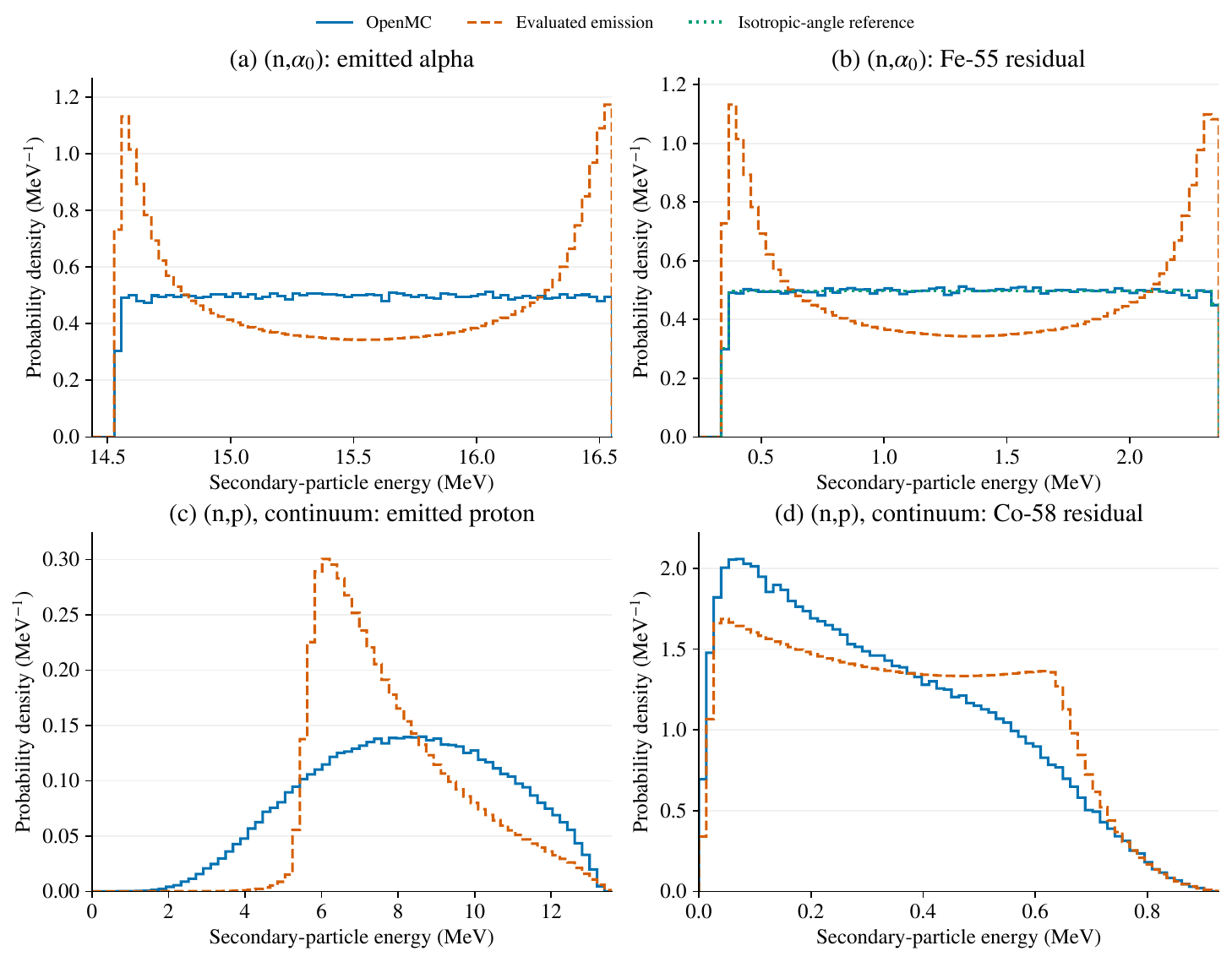}
\caption{Light-ion and recoil energy distributions for $^{58}$Ni at
\qty{14}{\MeV}. Fixed two-body energies determine the discrete channel, while
the isotropic emission assumed by OpenMC differs from the evaluated angular law;
the isotropic-angle reference in panel (b), which replaces the evaluated angular
law with isotropic emission, isolates that difference.}
\label{fig:charged-spectra}
\end{figure}

The comparisons in \cref{fig:recoil-neutron,fig:recoil-charged-multiparticle}
reduce each recoil distribution to its mean energy. Distributions with the same
mean can still differ in shape, and damage responses with a displacement
threshold depend on that shape. \Cref{fig:neutron-spectra,fig:charged-spectra}
therefore compare complete distributions for representative reactions at
\qty{14}{\MeV}. \Cref{fig:neutron-spectra} shows the recoil energy distributions
from OpenMC and from momentum balance for four reactions on $^{56}$Fe, a major
constituent of structural steels, together with the stored distributions for
continuum inelastic scattering and $(n,2n)$. The elastic recoil spectrum falls
by more than three orders of magnitude from its low-energy peak and retains a
structured tail to the kinematic limit near \qty{1}{\MeV}; OpenMC follows both
the peak and the tail, and the mean energies are \qtylist{87.6;88.2}{\keV} for
OpenMC and the reference. The discrete and continuum inelastic spectra coincide
in shape, with mean-energy differences of $+0.6\%$ and $+0.02\%$. The recoil
distribution stored for continuum inelastic scattering has a similar shape but a
mean 4.4\% higher, although momentum balance determines this recoil exactly. For
$(n,2n)$, OpenMC and the independent-emission momentum balance agree closely,
with mean energies of \qtylist{269;268}{\keV}. The stored distribution is a
narrow peak between about \qtylist{0.19;0.29}{\MeV}, and its mean of
\qty{241}{\keV} lies 11\% below OpenMC's. The peak is narrower than any
correlation between the two neutrons could produce. The width of the laboratory
distribution is set by the recoil energy in the center-of-mass frame, which is
smallest if the two neutrons always leave in opposite directions with momenta as
nearly equal as the energy budget allows. Even with this extreme correlation,
the evaluated neutron energy distribution and energy conservation require a mean
center-of-mass recoil energy of at least \qty{3.1}{\keV}. The stored
distribution has a mean of \qty{1.4}{\keV}, less than half that minimum, so it
is inconsistent with the neutron data in the same evaluation. With independent
emission, the mean center-of-mass recoil energy is \qty{36}{\keV}. Because the
two neutrons are emitted in sequence by different nuclei, their directions
should be only weakly correlated. The physical value should therefore lie close
to the independent-emission value, as OpenMC's distribution does.

\Cref{fig:charged-spectra} shows the light-ion and recoil energy distributions
from OpenMC and from the evaluated data for two reactions on $^{58}$Ni, the most
abundant nickel isotope. In the discrete-level reaction $(n,\alpha_0)$, two-body
kinematics fixes the alpha energy. In the continuum $(n,p)$ reaction, the
light-ion surrogate supplies the proton energy and angle. For $(n,\alpha_0)$,
OpenMC's alpha and $^{55}$Fe energies span the same kinematic intervals as the
evaluated distributions, about \qtyrange{14.5}{16.5}{\MeV} and
\qtyrange{0.33}{2.4}{\MeV}. The evaluated angular law peaks at forward and
backward emission, producing peaks at both ends of each interval, whereas
isotropic emission gives flat laboratory distributions. The laboratory mean
energies depend only on the mean emission cosine, which is close to zero for the
evaluated distribution, so they agree to better than 0.01\% despite the
different shapes, and the isotropic-angle reference coincides with OpenMC. The
example shows why close mean energies alone cannot establish close agreement of
full distributions. In the continuum $(n,p)$ reaction, the surrogate produces a
broad proton spectrum peaking near \qtyrange{8}{9}{\MeV}. The evaluated spectrum
rises sharply near \qty{5.5}{\MeV}, close to the barrier height
$V_C\approx\qty{5.6}{\MeV}$ obtained from \cref{eq:barrier}, and peaks near
\qty{6}{\MeV}. The surrogate places appreciable probability below that energy
and spreads the remainder over higher energies, raising the proton mean energy
by 4.8\%. The OpenMC $^{58}$Co recoil spectrum places more probability below
about \qty{0.35}{\MeV} and lacks the evaluated plateau that extends to about
\qty{0.65}{\MeV}, and its mean energy is 11.3\% lower. A reference that combines
the evaluated proton energies with OpenMC's angular distributions gives a mean
recoil energy within 0.3\% of OpenMC's, consistent with the finding across the
library that the surrogate's angular distribution dominates the differences at
\qty{14}{\MeV} in mean recoil energy.

\subsection{Deficiencies in stored recoil distributions}
\label{sec:results-stored}

Many evaluations store a distribution for the residual nucleus alongside those
of the emitted particles. Processing codes use these stored distributions
directly when they are present: NJOY computes damage-energy cross sections and
recoil matrices from them~\cite{macfarlane2010}, and SPECTRA-PKA multiplies the
resulting matrices by a multigroup neutron spectrum. Their accuracy therefore
matters beyond the comparisons above. For a reaction that emits one particle and
leaves a residual, the recoil distribution can be determined from momentum
balance with the evaluated distribution of the emitted particle, apart from the
momentum of de-excitation photons, which changes the mean recoil energy by at
most a few percent. If present in the ENDF evaluation, a stored distribution
should agree with the distribution inferred from momentum balance. For
multiparticle reactions, the comparison relies on an assumption of independent
emission and is therefore less conclusive.

\begin{figure}[pos=tbp]
\centering
\includegraphics[width=84mm]{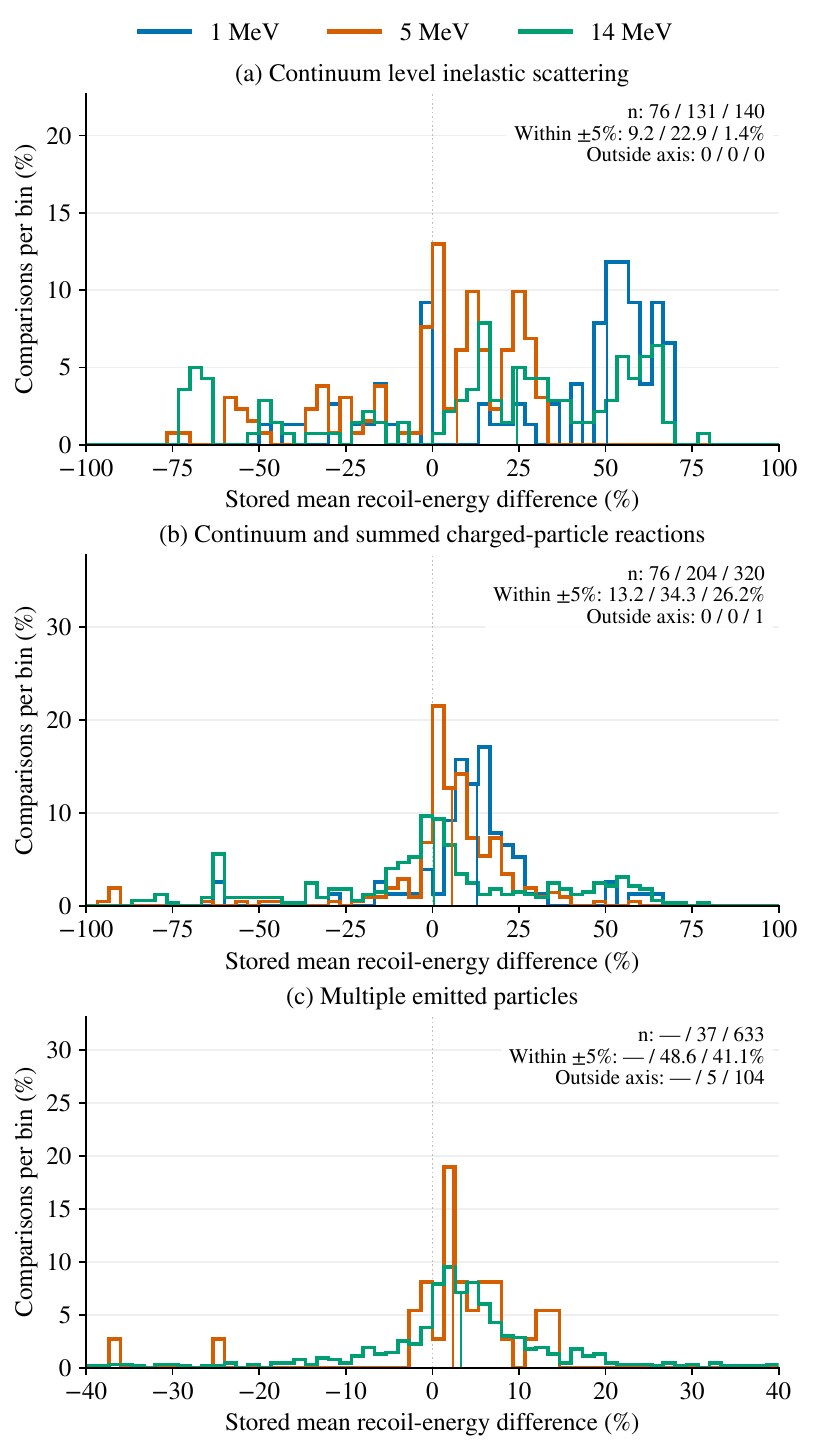}
\caption{Relative difference between the mean recoil energy of the distribution stored in
the evaluation and the momentum-balance mean for reactions in ENDF/B-VIII.1.
Annotations and median lines follow \cref{fig:recoil-charged-multiparticle}.}
\label{fig:stored-recoils}
\end{figure}

To assess the internal consistency of stored recoil distributions,
\Cref{fig:stored-recoils} shows histograms of the difference between the stored
and momentum-balance mean recoil energies, using the references and exclusions
of \cref{sec:results-reactions}. This figure shows that the stored distributions
are often inconsistent with the emission data in the same evaluation. For
continuum inelastic scattering, the stored mean recoil energies are
systematically too high, with median differences of 7--50\% depending on the
incident energy, and almost none agree with momentum balance within 5\% at
\qty{14}{\MeV}. For continuum and summed charged-particle reactions, the median
differences are smaller, but individual distributions vary widely in both
directions, and at most about a third agree within 5\%. Multiparticle reactions
at \qty{14}{\MeV} agree more closely on average, although that comparison
assumes independent emission.

Two problems account for much of the disagreement in single-particle reactions.
Nearly all stored distributions given in the center-of-mass frame contain no
angular information and are therefore isotropic, which the format permits as
adequate for energy deposition~\cite{endf102}. Momentum balance against a
forward-peaked emitted particle directs the actual recoil preferentially
backward in the center-of-mass frame, which lowers its laboratory energy, so an
isotropic distribution overestimates the mean. For $^{243}$Am continuum
inelastic scattering at \qty{14}{\MeV}, the stored center-of-mass energy agrees
with momentum balance, but the isotropic angular distribution alone raises the
laboratory mean by about 25\%. The stored center-of-mass energies are also often
inconsistent with the emitted particle: only about a fifth agree within 5\%, and
those for $^{109}$Ag and $^{75}$As continuum inelastic scattering at
\qty{14}{\MeV} are more than 50\% too high.

Some distributions appear to be stored in the wrong frame. For most of the
continuum inelastic sections that declare the residual in the laboratory frame,
the stored mean is below the kinetic energy the residual receives from the
motion of the center of mass alone, as expected if center-of-mass energies had
been stored under a laboratory label. The $^{203}$Tl distribution at
\qty{5}{\MeV}, with a mean of \qty{7.1}{\keV} against \qty{24.4}{\keV} from the
center-of-mass motion, has the magnitude of a center-of-mass spectrum.

Many stored $(n,2n)$ distributions violate kinematic limits. The largest recoil
energy is reached when both neutrons leave together, opposite the residual, and
about half of the stored distributions place more than 0.1\% of their
probability above 1.25 times this limit, a margin that covers the momentum of
de-excitation photons. The $^{86}$Kr distribution at \qty{14}{\MeV} extends to
\qty{904}{\keV} against a limit of \qty{91}{\keV}. Other stored $(n,2n)$
distributions are too narrow: 21 of the 134 that could be tested fall below the
bound applied to $^{56}$Fe in \cref{sec:results-reactions}, which holds for any
correlation between the two neutrons. They include the evaluations for
$^{54,56,57}$Fe, $^{50\text{--}54}$Cr, $^{235}$U, $^{238}$U, $^{55}$Mn, and the
five naturally occurring tungsten isotopes; the tungsten distributions also
appear to be stored in the wrong frame.

Some evaluations contain placeholder data. Stored recoil distributions are
sometimes reused without change over a wide range of incident energies, as
described in \cref{sec:results-reactions}; the $(n,2\alpha)$ distribution for
$^{75}$Se is identical from \qty{e-5}{\eV} to \qty{6}{\MeV}. As described in
\cref{sec:results-reactions}, some evaluations also contain distributions for
emitted particles represented as unit-area spikes between \num{0} and
\qty{e-5}{\eV}. In ENDF/B-VIII.1, 180 evaluations have such distributions at
incident energies where the reaction is open. Those for neutrons pass through
NJOY into the processed libraries and therefore affect transport; the $^{49}$V
$(n,2n)$ neutron distribution at \qty{12}{\MeV}, where the cross section is
\qty{8.9}{mb}, is one example.

Together, the deficiencies described in this section imply that stored recoil
distributions in ENDF/B-VIII.1 are generally not reliable enough to serve as
references for recoil production, and that workflows that use them directly
inherit their errors. The problems are not limited to ENDF/B-VIII.1: libraries
frequently share evaluations, and JEFF-4.0, FENDL-3.2c, and TENDL-2025 also
contain stored $(n,2n)$ distributions whose mean recoil energies are too low
based on the foregoing arguments. We recommend that nuclear data evaluators
apply momentum balance checks at the time an evaluation is assembled to identify
most of these problems. For reactions that emit a single particle, a stored
recoil distribution adds no information beyond the emitted-particle distribution
and can be derived from it. Reconstructing recoils during transport, as OpenMC
does, avoids relying on the stored distributions altogether.

\subsection{Comparisons with SPECTRA-PKA}
\label{sec:results-spectra}

The comparisons in \cref{sec:results-reactions} show how well OpenMC reproduces
the recoil distribution of each reaction. However, the actual recoil or PKA
spectrum in a material depends on the relative contributions of all reactions,
which in turn depend on the material composition and the neutron spectrum. To
assess this, we compared recoil spectra computed with OpenMC with those from
SPECTRA-PKA for two fusion materials, using the same nuclear data in both
calculations. Both calculations use TENDL-2023 data~\cite{koning2019}.
SPECTRA-PKA~\cite{spectrapka} uses the recoil matrices distributed by its
developers, which were processed with a modified version of NJOY and are
tabulated on 1,025 incident-energy groups from \qty{e-5}{\eV} to \qty{30}{\MeV}.
The OpenMC library was generated with OpenMC's standard workflow, which
processes each ENDF file with NJOY and converts the resulting ACE file to HDF5.
The two libraries were therefore processed with different versions of NJOY,
which may cause small differences.

Both applications use neutron spectra from the IAEA Compilation of Nuclear Data
Experiments for Radiation Characterisation (CoNDERC)~\cite{conderc}, calculated
for the European DEMO fusion reactor design with a helium-cooled pebble-bed
(HCPB) breeding blanket. The first application is nominal 316L stainless steel
at \qty{8.0}{\gram\per\cubic\centi\metre} under the spectrum at the vacuum
vessel. The second is natural tungsten at
\qty{19.3}{\gram\per\cubic\centi\metre} under the spectrum at the first wall. In
each case, the material forms a spherical shell at room temperature with an
inner radius of \qty{10}{\centi\metre} and a thickness of
\qty{0.1}{\centi\metre}. An isotropic point source sits at the center of the
spherical shell. Source energies are sampled from the 616 group-integrated
probabilities of the published spectrum, uniformly in energy within each group.
The shell does not represent the geometry of a vacuum vessel or first wall. The
source spectra, however, were computed for the actual DEMO geometry, so the
resulting PKA spectra are representative of those at the corresponding
locations, apart from self-shielding within the shell.

Each OpenMC simulation tracked 20 batches of $2.5\times10^6$ source neutrons
with recoil and light-ion production enabled and photon transport disabled. The
simulation included a tally that scored the production of each residual nuclide
and light ion in the shell on 200 logarithmic energy bins from \qty{e-5}{\eV} to
\qty{20}{\MeV}, for all reactions together and separately for elastic
scattering, capture, inelastic scattering (summing discrete and continuum
levels), and $(n,2n)$. The PKA spectra shown below sum the products with $Z>2$
over the isotopes of the material; emitted light ions are excluded, and
reactions not scored separately remain in the totals.

SPECTRA-PKA takes a multigroup neutron flux spectrum as input, so each OpenMC
simulation also included a tally of the volume-averaged flux in the shell in 709
groups. Because the same calculation produces this flux and OpenMC's PKA
spectra, the two describe the same neutron field. SPECTRA-PKA multiplies its
recoil matrices by the flux, so the yield per source neutron in recoil bin $h$
is
\begin{equation}
  Y_h = V\sum_k n_k\sum_g \Phi_g\,\sigma^{(k)}_{g\to h} ,
  \label{eq:multigroup-yield}
\end{equation}
where $V$ is the shell volume, $n_k$ is the number density of isotope $k$,
$\Phi_g$ is the volume-averaged flux per source neutron integrated over incident
group $g$, and $\sigma^{(k)}_{g\to h}$ is the cross section for producing a
recoil in bin $h$ from group $g$. \Cref{eq:multigroup-yield} follows from
integrating the local production rate over the uniform shell, so the volume
enters once. SPECTRA-PKA reports individual channels per unit total atom
density; we weighted them by parent atom fraction and verified that the weighted
channels sum to its material totals. In the SPECTRA-PKA version used (commit
4efa227), the capture estimator divides the overlap of each outgoing recoil bin
with the mapped recoil interval of an incident group by the width of the
outgoing bin. Conserving the capture cross section requires division by the
width of the mapped interval. We made this correction, which affects only the
capture estimator. The corrected estimator conserves the capture yield to within
$2\times10^{-11}$ in synthetic tests and, for both materials, reproduces an
independent multigroup calculation of the capture rate to the precision of
SPECTRA-PKA's output. The SPECTRA-PKA results shown here use this corrected
normalization with the original single-photon approximation and grouped cross
sections, which carry no self-shielding correction.

\begin{figure}[pos=tbp]
\centering
\includegraphics[width=\linewidth]{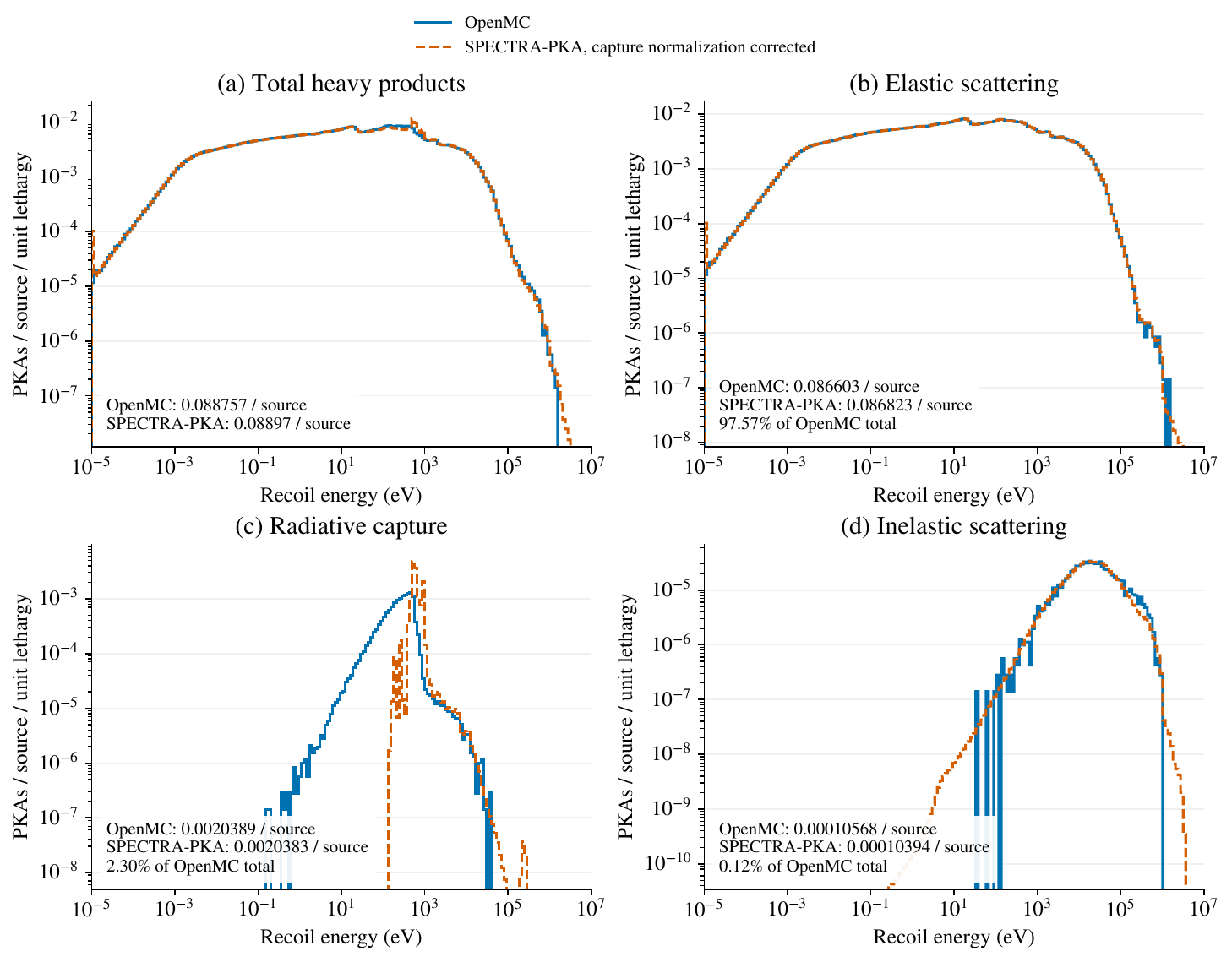}
\caption{PKA spectra in nominal 316L stainless steel under the DEMO
vacuum-vessel spectrum computed by OpenMC and SPECTRA-PKA using TENDL-2023 data.
Spectra give absolute production per source neutron per unit lethargy, that is,
each bin yield divided by $\ln(E_{\mathrm{high}}/E_{\mathrm{low}})$ for bin
edges $E_{\mathrm{low}}$ and $E_{\mathrm{high}}$. Each panel lists its integral
and, for individual reactions, its fraction of the OpenMC total.}
\label{fig:application-316l}
\end{figure}

\Cref{fig:application-316l} shows the PKA spectra computed by OpenMC and
SPECTRA-PKA for steel under the vacuum-vessel spectrum, in total and for the
main reactions. The two calculations agree closely: their total PKA yields
differ by 0.24\%. Elastic scattering supplies 97.6\% of OpenMC's PKAs, capture
2.30\%, and inelastic scattering 0.12\%. The total and elastic spectra agree
closely over more than ten decades of recoil energy, apart from the capture
features near \qty{500}{\eV} in the total. The inelastic integrals differ by
1.6\%, comparable with the 1.4\% counting uncertainty of the approximately 5,300
inelastic recoils scored by OpenMC. The capture yields agree within 0.03\%,
although the capture rate in the SPECTRA-PKA calculation is about 1\% higher
than the rate in transport, as discussed below. The capture spectra also differ
in shape. SPECTRA-PKA's single photon concentrates capture recoils in narrow
peaks between about \qty{200}{\eV} and \qty{1}{\keV}, at the recoil energy that
balances one photon carrying the full reaction energy. OpenMC samples several
photons whose momenta partially cancel, giving a broad distribution that extends
below \qty{1}{\eV} and ends near the single-photon limit.

\begin{figure}[pos=tbp]
\centering
\includegraphics[width=\linewidth]{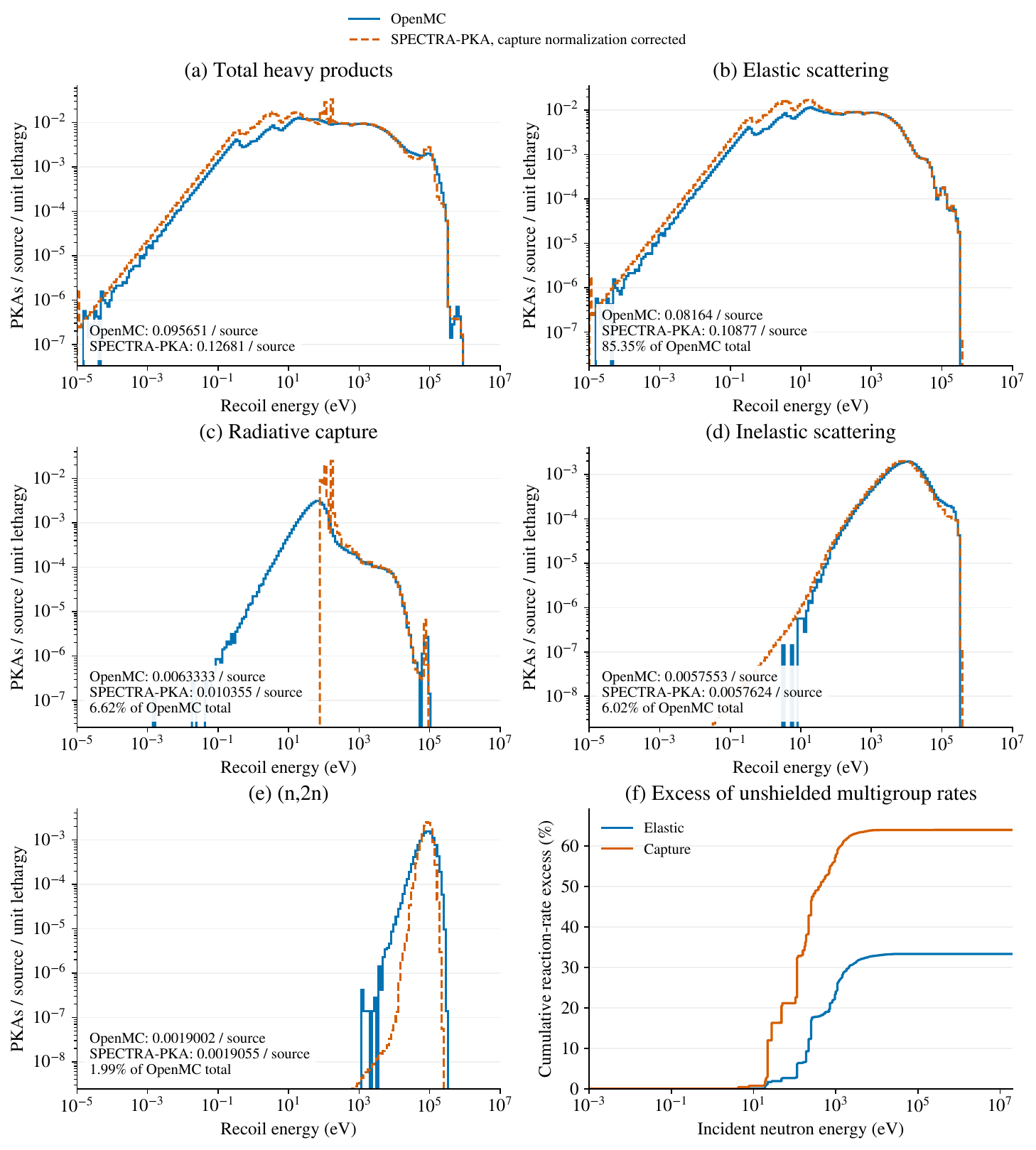}
\caption{PKA spectra in natural tungsten under the DEMO first-wall spectrum
computed by OpenMC and SPECTRA-PKA using TENDL-2023 data. Panel (f) shows the
cumulative excess of the multigroup reaction rates, \cref{eq:rate-excess}, for
elastic scattering and capture.}
\label{fig:application-w}
\end{figure}

\Cref{fig:application-w} shows the corresponding spectra for tungsten under the
first-wall spectrum and, in panel (f), the cumulative excess of the multigroup
reaction rates over the transport rates. For tungsten, the two calculations
differ substantially in absolute rates: SPECTRA-PKA gives 32.6\% more PKAs per
source neutron than OpenMC. Elastic scattering supplies 85.4\% of OpenMC's PKAs,
capture 6.62\%, inelastic scattering 6.02\%, and $(n,2n)$ 1.99\%. The inelastic
and $(n,2n)$ yields, which arise from fast neutrons, agree within 0.3\%, and the
inelastic spectra agree closely in shape. The capture spectra show the same
single-photon peaks seen for the steel, now near \qtyrange{100}{200}{\eV}, with
OpenMC's broad distribution extending to lower energies. The OpenMC $(n,2n)$
distribution is broader than the SPECTRA-PKA distribution, with more probability
below about \qty{30}{\keV} and a slightly higher endpoint. SPECTRA-PKA's
$(n,2n)$ matrices are processed from the recoil distributions stored in
TENDL-2023, so this difference reflects those stored distributions
(\cref{sec:results-stored}) as well as OpenMC's independence assumption.
Reactions that use the light-ion surrogate contribute less than 0.01\% of PKAs
in either application, so the surrogate has no meaningful effect on these
spectra.

The largest differences are in the elastic and capture yields. SPECTRA-PKA
gives 33\% more elastic recoils than OpenMC, whereas OpenMC's scored elastic
recoils agree with its own count of elastic reactions to 1.7 parts per million.
To understand the source of these differences, we compared the reaction rates
implied by the SPECTRA-PKA input, the 709-group flux multiplied by the group
cross sections, with the rates tallied during transport, resolved by isotope and
incident energy. For reaction $r$, we define the cumulative excess of the
multigroup rates through incident-energy group $j$ as
\begin{equation}
  \Delta_r(j) = \frac{\sum_{g\le j}\bigl(R^{\mathrm{group}}_{r,g}
    - R^{\mathrm{transport}}_{r,g}\bigr)}{\sum_g R^{\mathrm{transport}}_{r,g}} ,
  \label{eq:rate-excess}
\end{equation}
where $R_{r,g}$ is the reaction rate per source neutron in group $g$ from the
multigroup calculation or from transport; summing over all groups gives the
total excess. The total excess is about 33\% for elastic scattering and 64\%
for capture. Nearly all of the excess comes
from incident energies below \qty{10}{\keV}, so the extra elastic recoils lie
almost entirely below about \qty{100}{\eV}.

The reaction-rate comparisons point to resonance self-shielding as the source of
the excess, the same effect that Gilbert et al.\ found to cause overpredicted
rhenium production in multigroup transmutation calculations for
tungsten~\cite{gilbert2017}. For fixed pointwise cross sections, the transport
rate of reaction $r$ is $R_r=V\sum_kn_k\int\phi(E)\sigma_{r,k}(E)\,\mathrm dE$,
where $\phi(E)$ is the volume-averaged differential flux per source neutron and
$\sigma_{r,k}$ is the microscopic cross section of isotope $k$. The multigroup
calculation replaces the integral by $\sum_g\Phi_g\bar\sigma_{r,k,g}$, which
agrees with it only when the group cross section $\bar\sigma_{r,k,g}$ is
weighted by the actual flux within the group. The tungsten shell,
\qty{0.1}{\centi\metre} thick, is geometrically thin but optically thick at
strong resonances; for example, its total optical thickness reaches about 14 at
\qty{248}{\eV}, within the \qtyrange{239.88}{251.19}{\eV} group that contributes
the largest single elastic excess. A group average formed before transport
cannot represent the resulting flux depression. In the unresolved-resonance
range, transport also samples cross sections from probability tables, an effect
that a smooth cross section multiplied by a scalar flux spectrum omits.

\begin{table}[tb]
\centering
\caption{Total excess of the multigroup reaction rates over the rates calculated
in transport, \cref{eq:rate-excess}, in percent.}
\label{tab:rate-controls}
\begin{tabular}{lrrr}
\toprule
Calculation & W elastic & W capture & Steel capture \\
\midrule
Coarse groups & $33.30\pm0.06$ & $63.96\pm0.21$ & $1.035\pm0.031$ \\
Fine flux, probability tables enabled & 4.09 & 4.13 & $-0.0012$ \\
Fine flux, probability tables disabled & 0.00015 & 0.00064 & --- \\
\bottomrule
\end{tabular}
\end{table}

To confirm that self-shielding causes the excess, we recomputed the multigroup
rates from the pointwise cross sections and a fine-group flux tallied on a group
structure formed by the union of the cross-section energy grids. This
calculation was also repeated with probability tables disabled.
\Cref{tab:rate-controls} summarizes the results. With the 709-group flux, the
pointwise cross sections give the same elastic rate as the SPECTRA-PKA matrices.
The fine-group flux removes most of the excess, leaving about 4\% for both
reactions, concentrated in the unresolved resonance range, particularly that of
$^{183}$W. With probability tables disabled, the fine-group rates agree with the
transport rates, so this remainder comes from the probability-table treatment of
unresolved resonances. For steel, the multigroup capture rate is only about 1\%
above the transport rate, and the fine-group flux removes it.

\subsection{Computational cost}
\label{sec:results-cost}

The third study measures the additional execution time and memory associated
with recoil production and PKA scoring, separating the cost of generating
products from the cost of tallying them. The thin-shell applications involve too
few collisions per history to measure this cost, so the benchmark is a
collision-rich solid sphere of nominal 316L stainless steel,
\qty{30}{\centi\metre} in radius, at the composition, density, and temperature
of \cref{sec:results-spectra}, with a central isotropic point source of
\qty{14}{\MeV} neutrons and a vacuum boundary. Each source neutron undergoes
about 40.7 collisions. All runs use TENDL-2023 data and disable photon
transport. We timed three cases: recoil production disabled; recoil and
light-ion production enabled without production tallies; and production enabled
with a production tally of nine reaction bins, ten products (two light ions and
eight heavy residuals), and 80 energy bins, for 7,200 bins in total.

The measurements were made on one node of the Improv cluster at Argonne National
Laboratory, which has two 64-core AMD EPYC 7713 processors, using two MPI ranks
with 32 OpenMP threads per rank. Each run simulated 20 batches of $10^6$
particles, and each case was run six times after one untimed warm-up run. We
define the execution time as the time OpenMC spends transporting particles, as
measured by its internal transport timer; it excludes initialization, such as
loading nuclear data. Memory is the sum of the peak memory use of the two MPI
ranks. \Cref{tab:performance} shows the measured execution times and memory
usage. Relative to the runs without recoil production, enabling recoil
production increases the execution time by 4.9\%, and also scoring the 7,200-bin
production tally increases it by 14.4\%; each value is the mean over the six
repetitions of the ratio of execution times within a repetition. Scoring the
tally therefore adds about 9\% beyond generating the recoils, nearly twice the
cost of generation itself. Peak memory increases by at most 0.5\%.

\begin{table}[tb]
\centering
\caption{Measured execution time and memory usage on one Improv node. Entries give the mean and sample standard deviation over the six runs.}\label{tab:performance}
\begin{tabular}{lrrr}
\toprule
Case & Execution time (s) & Relative execution time & Memory (MiB) \\
\midrule
Recoil production disabled & 43.05 $\pm$ 0.08 & 1.000 & 600.5 $\pm$ 0.7 \\
Recoil production enabled & 45.18 $\pm$ 0.03 & 1.049 $\pm$ 0.002 & 600.0 $\pm$ 1.1 \\
Production enabled, 7,200-bin tally & 49.25 $\pm$ 0.12 & 1.144 $\pm$ 0.005 & 603.6 $\pm$ 0.7 \\
\bottomrule
\end{tabular}
\end{table}

\section{Conclusions}
\label{sec:conclusions}

We have implemented the production of nuclear recoils and light ions during
neutron transport in OpenMC. The residual nucleus from a neutron-induced
reaction is reconstructed at the collision from the sampled neutral particles,
and, where the processed data omit them, from modeled light ions, with a shared
energy budget constraining every constructed final state. The capability enables
users to generate detailed PKA spectra broken down by reaction, product species,
and energy, removing the need for a separate multigroup calculation with recoil
matrices.

To assess how well OpenMC reproduces the recoil distributions implied by
evaluated data, we compared its recoil and light-ion distributions with
references constructed from the ENDF/B-VIII.1 emission data. Where kinematics
constrain the final state, agreement is close: mean recoil energies for elastic
and inelastic neutron scattering agree within a few percent or better, and the
differences for discrete charged-particle levels come mainly from the assumption
of isotropic emission. For continuum and summed charged-particle reactions,
which rely on the light-ion surrogate, mean recoil energies differ by several to
more than ten percent, mostly because of the surrogate's angular distribution at
high incident energies and its energy distribution at low ones. For a surrogate
with nine coefficients shared by all nuclides, ion species, and incident
energies, this agreement is reasonable. For multiparticle reactions, OpenMC's
mean recoil energies lie a median of about 7\% below the recoil distributions
stored in the evaluations, and about 4\% below for $(n,2n)$.

We also tested the recoil distributions stored in ENDF/B-VIII.1 against momentum
balance with the emission data in the same evaluations. The stored distributions
are frequently inconsistent with those data. They often assume isotropic
emission, carry center-of-mass energies inconsistent with the emitted particles,
appear to be stored in the wrong frame, extend beyond kinematic limits, or are
reused unchanged across wide ranges of incident energy. Because NJOY and
SPECTRA-PKA use stored distributions directly when they are present, these
errors propagate into damage-energy cross sections and PKA matrices. Checking
stored distributions against momentum balance when evaluations are assembled
would identify most of them, and reconstructing recoils during transport avoids
them.

To assess OpenMC's PKA spectra for material compositions composed of multiple
nuclides, we compared them with spectra computed by SPECTRA-PKA for two
fusion-relevant materials using the same TENDL-2023 data. For 316L stainless
steel under a vacuum-vessel spectrum, the two workflows agree within 0.24\% in
total PKA yield, with close total and elastic spectra. For tungsten under a
first-wall spectrum, the SPECTRA-PKA calculation overpredicts the elastic and
capture rates by about 33\% and 64\% because the underlying recoil matrices lack
self-shielding. The approach in OpenMC avoids this problem because it is not
subject to any multigroup approximations. Even accounting for self-shielding
effects, the capture spectra retain differences from the two workflows'
treatments of photon emission.

Finally, we measured the computational cost on a collision-dominated benchmark.
On one Improv node, recoil generation increased the execution time by about 5\%,
and recoil generation together with a representative recoil production tally
increased it by about 14\%, with no meaningful change in memory use.

The method presented here has two main limitations. It reproduces recoil
distributions closely for reactions governed by two-body kinematics, but for
reactions that emit several particles it samples them independently and
therefore neglects correlations between them; the same applies to the photons
emitted in capture. For charged-particle reactions whose light-ion distributions
are not available in the processed data, the light-ion surrogate is an
approximation: it gives mean recoil energies within several to more than ten
percent but does not resolve the detailed shape of the evaluated spectra. That
being said, these reactions generally contribute little to PKA production; in
both material applications considered here, they accounted for less than 0.01\%
of PKAs.

Over the course of this work, we encountered many questionable data in the
evaluations. Some of these problems have been reported before. Chen and Bernard
identified physically impossible stored recoil distributions and recoil data
stored in the wrong frame~\cite{chen2022data}. Their study and an earlier one by
Chen~\cite{chen2021n2n} found that the stored tungsten $(n,2n)$ recoil
distributions yield much less damage than the neutron distributions imply. The
earlier study also estimated $(n,2n)$ damage with the two neutrons treated as
independent or as identical, but did not test stored distributions against a
bound that holds for any correlation between them. Using such a bound, we found
stored $(n,2n)$ recoil distributions for iron, chromium, and uranium, among
others, that are narrower than the neutron data in the same evaluation allow.
Two other problems do not appear to have been reported: zero-energy placeholder
distributions, and Kalbach--Mann pre-equilibrium fractions that drop abruptly to
zero at the highest outgoing energies. These problems affect the present work in
two ways. First, comparing OpenMC with the recoil distributions stored in the
evaluations is difficult when those distributions cannot be trusted. Second, the
light-ion surrogate was fitted to evaluated distributions, so it can be no more
accurate than the data it was fitted to.

In this work, we have not considered the integration of PKA spectra into
downstream radiation damage calculations. However, the PKA spectra computed by
OpenMC could be directly weighted with a damage response (such as NRT dpa or
arc-dpa) or used to generate the initial conditions of molecular dynamics
cascade simulations, which would be a natural extension of the present work.

\section*{Acknowledgments}

We gratefully acknowledge the computing resources provided on Improv, a
high-performance computing cluster operated by the Laboratory Computing
Resource Center at Argonne National Laboratory. This work was supported by the
U.S. Department of Energy, Office of Science, Office of Fusion Energy Sciences
under Contract DE-AC02-06CH11357.

\section*{Data and code availability}

The data that support the findings of this study are openly available at the
following DOI:
\href{https://doi.org/10.5281/zenodo.24841211}{10.5281/zenodo.24841211}.

\section*{Declaration of generative AI and AI-assisted technologies in the manuscript preparation process}

During the preparation of this work the authors used Codex (GPT-5 and GPT-6
models) and Claude Code (Opus 5.5) to assist with software development, data
analysis, writing, and review. After using this tool/service, the authors
reviewed and edited the content as needed and take full responsibility for the
content of the published article.

\section*{CRediT authorship contribution statement}

\textbf{Paul K. Romano}: Conceptualization, Methodology, Software,
Investigation, Visualization, Data curation, Writing -- original draft, Writing
-- review \& editing. \textbf{Ethan E. Peterson}: Funding acquisition, Writing
-- review \& editing.

\bibliographystyle{unsrtnat}
\bibliography{references}

\end{document}